\documentclass[letterpaper,runningheads,envcountsame,envcountsect,orivec]{llncs}
\usepackage[headings]{fullpage}
\usepackage[T1]{fontenc}
\usepackage{lmodern}
\usepackage{amsmath,amssymb,mathtools}
\usepackage{microtype}
\usepackage[unicode,hidelinks,hypertexnames=false,bookmarksnumbered=true,bookmarksdepth=2]{hyperref}
\hypersetup{pdftitle={Homotopy Type Theory and Elementary ∞-Toposes: Proof of the Internal Language Conjecture},
 pdfauthor={Yoshihiro Maruyama},
 pdfkeywords={Homotopy type theory, Elementary ∞-toposes, Univalent universes, Contextual models, Simplicial localization, Derived mapping space, Internal language conjecture},
 pdfsubject={Univalent universes and the localization of strict contextual models}}
\newcommand{\C}{\mathcal C}
\newcommand{\T}{\mathcal T}
\newcommand{\X}{\mathcal X}
\newcommand{\E}{\mathcal E}
\newcommand{\B}{\mathcal B}
\newcommand{\A}{\mathcal A}
\newcommand{\Psh}{\operatorname{PSh}}
\newcommand{\Map}{\operatorname{Map}}
\newcommand{\Fun}{\operatorname{Fun}}
\newcommand{\Eq}{\mathsf{Equiv}}
\newcommand{\RelEquiv}{\mathsf{RelEquiv}}
\newcommand{\fib}{\mathsf{fib}}
\newcommand{\El}{\mathsf{El}}
\newcommand{\Id}{\mathsf{Id}}
\newcommand{\Ty}{\mathsf{Ty}}
\newcommand{\id}{\mathrm{id}}
\newcommand{\op}{\mathrm{op}}
\newcommand{\core}{^{\simeq}}
\newcommand{\lcc}{\mathrm{lcc}}
\title{Homotopy Type Theory and Elementary \texorpdfstring{$\infty$}{∞}-Toposes:\\
Proof of the Internal Language Conjecture}
\titlerunning{Homotopy Type Theory and Elementary $\infty$-Toposes}
\author{Yoshihiro Maruyama}
\authorrunning{Y. Maruyama}
\institute{Kyoto University\\\email{maruyama@i.h.kyoto-u.ac.jp}}
\begin{document}
\maketitle
\begin{abstract}
We prove an exact correspondence between
elementary $\infty$-toposes and
homotopy type theory with enough univalent universes.
We define an elementary \(\infty\)-topos as a finitely complete,
locally cartesian closed \(\infty\)-category in which every morphism
belongs to a pullback-stable class \(S_p\) that is classified by a
univalent morphism \(p\), contains the identity of the terminal object
and the relative diagonal of \(p\), and is closed under composition
and dependent products.
Specifically, we prove that context localization induces an equivalence
between the $\infty$-category of elementary $\infty$-toposes and
the $\infty$-category of models of homotopy type theory
with enough univalent universes.
Every small coherent diagram of elementary \(\infty\)-toposes lifts, up
to natural equivalence, to the localization of strict models. For an
ordinary indexing category, a strict realization on a full sieve extends,
up to objectwise weak equivalence, to a strict realization of the whole diagram.
The equivalence induced by context localization extends to models with a
specified universe and elementary \(\infty\)-toposes with a specified
closed univalent classifier. The mapping space between such objects is the union of
components represented by locally cartesian closed functors that preserve
the specified classifier up to equivalence.
\end{abstract}

\section{Introduction}

The internal language conjecture asks whether a suitable form of
homotopy type theory with univalent universes serves as the internal
language of elementary $\infty$-toposes \cite{KL,ShulmanElementary}.
In one direction, a model determines an $\infty$-category by inverting
the internal homotopy equivalences in its category of contexts.
In the other, an elementary $\infty$-topos should determine a type
theory in which types over a context describe families over the
corresponding object and substitution acts by pullback. The conjecture
asserts that these constructions are inverse up to equivalence, both on
objects and on the spaces of structure-preserving maps between them.

Kapulkin and Lumsdaine formulated the conjecture for two fragments
of dependent type theory and then proposed the extension to univalent
universes \cite{KL}. The first
fragment has unit, dependent sums and intensional identity types.
Kapulkin and Szumi{\l}o established its correspondence with finitely
complete $\infty$-categories in the setting of Joyal's tribes \cite{KS}.
Nguyen and Uemura proved the finite-limit conjecture using $\infty$-type
theories \cite{NU}. The second fragment adds dependent products with
function extensionality. Kapulkin showed that these products give right
adjoints to pullback after context localization \cite{Kapulkin}.
Cherradi proved the corresponding Dwyer--Kan equivalence between
$\pi$-tribes and locally cartesian closed quasicategories \cite{Cherradi}.

Adding univalent universes raises the question of which families a
universe classifies. Gepner and Kock identified univalent families in a
presentable locally cartesian closed $\infty$-category with bounded
local classes of maps. In their terminology, a pullback-stable class is
local if its presheaf of families and their equivalences sends small
colimits of bases to limits of spaces \cite{GK}.
For Grothendieck $\infty$-toposes,
Shulman constructed presentations that interpret strict univalent
universes \cite{Shulman}, and Uemura gave a modal type-theoretic
interpretation for diagrams of $\infty$-logoses \cite{Uemura}.
Rasekh's axioms for an elementary higher topos include finite limits
and colimits, a subobject classifier and sufficient complete
Segal universes \cite{Rasekh}. Cherradi used the Yoneda
embedding to construct a model of homotopy type theory for each
elementary higher topos satisfying his axioms, which include closure
of the classified families under fiberwise finite limits and colimits
\cite{CherradiYoneda}.

Apol and Petrowitsch approached the conjecture from the type-theoretic
side. They proved that a model with enough univalent universes closed
under the type formers presents a finitely complete, locally cartesian
closed $\infty$-category. For every arrow $f\colon A\to B$ in this
$\infty$-category, there exist a univalent family $p\colon\widetilde U\to U$
and a map $a\colon B\to U$ such that $f\simeq a^*p$ over $B$. The family
$p$ can be chosen so that its class of pullbacks is closed under composition
and dependent products \cite{AP}.
Throughout this paper, we use \emph{elementary $\infty$-topos} in
the sense of Definition~\ref{def:target}: it is an $\infty$-category
with finite limits and cartesian closed slices such that, for each
arrow $f$, there is a univalent classifier $p$ whose closed pullback class $S_p$
contains $f$, $\id_1$, and $\Delta_p$. In type-theoretic terms, the condition
$\Delta_p\in S_p$ amounts to the property that the identity types of
every decoded family have codes in the same universe.
Section~\ref{sec:definitions} shows that under this single-arrow axiom,
every finite list of arrows, even over different bases, admits a common
closed univalent classifier (Proposition~\ref{prop:joint}).

We prove the internal language conjecture for homotopy type theory
with enough univalent universes and elementary $\infty$-toposes in
this sense (Theorem~\ref{thm:main}).
We use ordinary dependent sums with judgmental computation and
propositional $\eta$, and dependent products with judgmental $\beta,\eta$.
Every elementary $\infty$-topos is equivalent to the localized context
category $LM$ of some strict model $M$ with enough univalent universes.
For any two such models $M$ and $N$, context localization identifies
the derived space of strict homomorphisms $M\to N$ with the space of
functors $LM\to LN$ that preserve finite limits and dependent products.

To construct an inverse to context localization, we start with a coherent
diagram of elementary $\infty$-toposes indexed by a small ordinary
category $J$. With no models prescribed, the construction of
Section~\ref{sec:mixed-realization} uses telescopes of finite-rank codes in
simplicial presheaves to produce a strict $J$-diagram of models whose
context localization is naturally equivalent to the given diagram
(Theorem~\ref{thm:comparison-construction}). For an arbitrary small
indexing $\infty$-category $K$, we apply the construction over the
category of simplices of $K$. In the localization of strict models,
the resulting diagram descends along the last-vertex map to a lift of
the original $K$-diagram (Theorem~\ref{thm:semantic-diagrams}).

To compare a prescribed model $M$ with the reconstruction of $LM$,
Section~\ref{sec:prescribed} uses the relative form of the same
construction. If a compatible strict diagram $M_\bullet$ is prescribed on a full
sieve $I_r$, the realization $P$ comes with a natural transformation
$P|_{I_r}\to M_\bullet$ whose components are weak equivalences.
Suppose two strict $J$-diagrams come with natural
equivalences from their localizations to the same semantic diagram.
These equivalences form a cospan. Realizing it with the two strict
diagrams prescribed at its outer vertices gives a zigzag of objectwise
weak equivalences between them. In the proof of full faithfulness,
this zigzag compares a diagram of prescribed models with its
reconstruction. For a fixed reconstruction, the comparison with any small
diagram of models in its domain of applicability is unique up to a
contractible space of choices, including the homotopy expressing
compatibility with context localization (Theorem~\ref{thm:main}).

Section~\ref{sec:marked-models} extends the correspondence to \emph{marked models},
that is, models with a specified strict universe. Given a closed univalent classifier $p$ in $LM$
and finitely many types of $M$ whose localized displays it classifies,
we realize $p$ by a strict universe in $M$ with codes that decode
judgmentally to the given types (Proposition~\ref{prop:marked-realization}).
We use a relation model to compare markings whose localized decoders
classify the same arrows and compute the derived mapping spaces between marked
models by descent.
If the specified universes in $M$ and $N$ have localized decoding
families $p$ and $q$, respectively, the marked mapping space is the
union of components of the unmarked mapping space represented by functors
$F:LM\to LN$ for which $F(p)\simeq q$ in the arrow category of $LN$
(Corollary~\ref{cor:marked-correspondence}).

\section{Univalent classifiers and strict models}
\label{sec:definitions}

\paragraph{Size convention.}
We work with set-sized models, simplicial categories and diagrams and
assume arbitrarily large strongly inaccessible cardinals. In the
fixed-universe formulation, take the universe of small objects to be $V_\kappa$,
where $\kappa$ is strongly inaccessible and the strongly inaccessible cardinals
below $\kappa$ are unbounded in $\kappa$. Use an outer universe for the
categories of all small objects. We assume that each semantic
$\infty$-category admits a simplicial presentation in the universe of small objects.
These size assumptions suffice for all the constructions below on small diagrams.

For an arrow $p:\widetilde U\to U$ in a finitely complete
$\infty$-category $\E$, let $S_p$ be the replete class of its pullbacks.
For an $\infty$-category $D$, write $D\core$ for its maximal subgroupoid.
For $x,y\in D$, the mapping space $\Map_{D\core}(x,y)$ is the space
of equivalences from $x$ to $y$ in $D$.
Univalence of $p$ means that, for each $\Gamma$, the decoding map
\begin{equation}\label{eq:classifying}
  d_{p,\Gamma}\colon\Map_\E(\Gamma,U)\longrightarrow(\E_{/\Gamma})\core,\qquad
  a\longmapsto a^*p
\end{equation}
is a monomorphism of spaces, meaning that each of its homotopy fibers
is empty or contractible.
Thus it identifies its domain with the union of the components of
$(\E_{/\Gamma})\core$ represented by arrows in $S_p$
\cite{AP}.
In particular, for $a,b:\Gamma\to U$, decoding identifies paths from
$a$ to $b$ with equivalences $a^*p\simeq b^*p$ over $\Gamma$.
When $\E$ is locally cartesian closed, naturality in $(\Gamma,a,b)$
and Yoneda give the corresponding equivalence over $U\times U$ from
the diagonal of $U$ to the object of equivalences between the two
pullbacks of $p$ along the projections. This map sends a constant
path to the identity equivalence of the decoded fiber.

For $f:Y\to X$ in a locally cartesian closed $\E$, the dependent product
$\Pi_f:\E_{/Y}\to\E_{/X}$ is the right adjoint to pullback $f^*$.
A class of arrows is \emph{pullback-stable} if it contains every pullback
of each of its members. Apol and Petrowitsch call such a class
\emph{local}~\cite{AP}. A pullback-stable class $S$ is \emph{closed} if
$f\circ g$ and $\Pi_f(g)$ belong to $S$ whenever $g:Z\to Y$ and
$f:Y\to X$ belong to $S$. The class $S_p$ is pullback-stable by
construction. For univalent $p$, \eqref{eq:classifying} identifies the
presheaf of $S_p$-families and their equivalences with $\Map_\E(-,U)$.
This presheaf sends every small colimit that exists in $\E$ to a limit of
spaces, giving the descent condition of Gepner and Kock~\cite{GK}.

\begin{definition}\label{def:target}
We call a finitely complete, locally cartesian closed \(\infty\)-category
an \emph{elementary \(\infty\)-topos} if, for every morphism \(f\), there
is a univalent morphism \(p\) classifying a pullback-stable class \(S_p\)
that is closed and contains \(f\), the identity of the terminal object, and the
relative diagonal of \(p\).
A \emph{closed univalent classifier} is a univalent morphism
$p:\widetilde U\to U$ for which $S_p$ is closed and contains both
$\id_1$ and $\Delta_p:\widetilde U\to\widetilde U\times_U\widetilde U$.
Let $\T$ be the $\infty$-category of these elementary $\infty$-toposes
and functors preserving finite limits and dependent products. A functor
$F$ preserving finite limits preserves dependent products if, for each
composable pair $Z\xrightarrow{g}Y\xrightarrow{f}X$, the canonical map
$F(\Pi_f g)\to\Pi_{F(f)}(F(g))$ is an equivalence over $F(X)$.
For $\E,\E'\in\T$, write $\Fun_{\lcc}(\E,\E')$ for
the full subcategory of $\Fun(\E,\E')$ spanned by these functors.
Its core is the mapping space from $\E$ to $\E'$ in $\T$.
\end{definition}

For a closed univalent
classifier $p$, pulling back $\id_1$ gives every identity, and pulling
back $\Delta_p$ gives the diagonal $\Delta_f$ of every $f\in S_p$.
Apol and Petrowitsch require every arrow to belong to a closed
pullback-stable class classified by a univalent morphism~\cite{AP}.
Proposition~\ref{prop:joint} gives an equivalent formulation of the
universe axiom in Definition~\ref{def:target}. It suffices that each
arrow admit a univalent classifier $p$ whose class $S_p$ is closed under
composition and dependent products of composable members and contains
$\Delta_p$. Under this hypothesis, the classifiers can be chosen to
classify the unit as well. To see how the unit enters the construction,
first choose such a $p$ for a family $X\to1$, with classifying point
$t:1\to U$. The first projection $\widetilde U\times_U\widetilde U\to
\widetilde U$ is a pullback of $p$, so its composite with $\Delta_p$
gives $\id_{\widetilde U}\in S_p$. Applying $\Pi_p$ gives
$\id_U\in S_p$, and pulling back along $t$ gives $\id_1\in S_p$.
The following argument then produces the classifiers of
Definition~\ref{def:target} even for families over arbitrary bases.

\begin{proposition}\label{prop:joint}
In a finitely complete, locally cartesian closed $\infty$-category, every
finite list of arrows admits a common closed univalent classifier if and
only if each arrow has a univalent classifier whose pullback class is
closed under composition, dependent products, and relative diagonals.
\end{proposition}
\begin{proof}
For each object $X_i$ in a finite nonempty list, choose a classifier
$p_i:E_i\to U_i$ for $X_i\to1$. The preceding argument supplies a
point $e_i:1\to U_i$ classifying the terminal family. Choose a classifier
$q$ for $\prod_i p_i$. Pull back $\prod_i p_i$ along
$U_j\to\prod_i U_i$ using the identity in position $j$ and the points
$e_i$ elsewhere. The result is equivalent to $p_j$. Thus
$S_{p_j}\subseteq S_q$ for every $j$, and $q$ classifies the identities
as well as all $X_i\to1$. For a list $f_j:A_j\to B_j$, use all its
domains and codomains as the $X_i$. The graph $A_j\to A_j\times B_j$
is the pullback of $\Delta_{B_j\to1}$ along
$(f_j\operatorname{pr}_1,\operatorname{pr}_2)$. The projection to $B_j$
is a pullback of $A_j\to1$. Their composite is $f_j$, so $f_j\in S_q$.
For the empty list, use the list consisting of $\id_1$. Taking singleton
lists proves the converse.\qed
\end{proof}

\paragraph{Strict contextual models.}
We use the split contextual categories of
\cite{KLS}. In a split contextual category $M$, a context
is a finite telescope rooted at the empty context. Over $\Gamma$, there
is a set $\Ty_M(\Gamma)$ of types.
A type $A$ specifies a display $\Gamma.A\to\Gamma$, whose sections
are its terms. The chosen pullbacks along substitutions act strictly
functorially on types and terms. We use a unit with its point and
eliminator, dependent sums, intensional
identity types with reflexivity and the path-induction eliminator $J$,
and dependent products with judgmental $\beta,\eta$.
For $A\in\Ty_M(\Gamma)$ and $B\in\Ty_M(\Gamma.A)$, write
$i:\Gamma.A.B\to\Gamma.\Sigma(A,B)$ for the pairing map over $\Gamma$.
A motive $C$ over $\Gamma.\Sigma(A,B)$ and a term $d$ of $i^*C$
determine a specified dependent eliminator $\mathsf{split}_{C,d}$,
a term of $C$ strictly stable under substitution and satisfying
$\mathsf{split}_{C,d}((x,y))\equiv d(x,y)$
\cite{KLS}. Applying the eliminator to define the two
projections gives a substitution $r=(\mathsf{pr}_1,\mathsf{pr}_2)$
over $\Gamma$ with $ri=\id_{\Gamma.A.B}$ by judgmental computation.
For an arbitrary sum element $z$, sum induction with branch
$\mathsf{refl}_{(x,y)}$ gives the fiberwise path
\begin{equation*}\tag{$\Sigma$-$\eta$}\label{eq:sum-eta}
 \eta_z:\Id_{\Sigma(A,B)}\bigl((\mathsf{pr}_1 z,\mathsf{pr}_2 z),z\bigr).
\end{equation*}
Thus $ir$ is internally homotopic to the identity over $\Gamma$.
The unit and identity eliminators compute
judgmentally at their constructors.

For $x,y:A$, write $x=y$ for the identity type $\Id_A(x,y)$ and
$\mathsf{refl}_x:x=x$ for reflexivity at $x$. For
$f,g:\prod_{x:A}B(x)$, evaluation at each $x:A$ induces the canonical map
$\mathsf{happly}:(f=g)\to\prod_{x:A}(f(x)=g(x))$.
Function extensionality specifies an operator
and a term witnessing its propositional computation at reflexivity
\cite{KLS},
\[
 \mathsf{ext}_{f,g}\colon
 \Bigl(\prod_{x:A}(f(x)=g(x))\Bigr)\to(f=g),\qquad
 \mathsf{extcomp}_f\colon
 \mathsf{ext}_{f,f}(\lambda x.\mathsf{refl}_{f(x)})=\mathsf{refl}_f .
\]
All rules are stable under substitution.
In internal formulas, we write
$\mathsf{isContr}(A)=\sum_{c:A}\prod_{x:A}(c=x)$.
For $f:A\to B$ and $b:B$, put $\fib_f(b)=\sum_{a:A}(f(a)=b)$.
Thus our type of equivalences is
$\Eq(A,B)=\sum_{f:A\to B}\prod_{b:B}\mathsf{isContr}(\fib_f(b))$.
This fixes the expression for the univalence witness throughout.

A \emph{strict closed univalent universe}, or \emph{strict universe}
for short, consists of a closed type $U$, a decoding type
$a:U\vdash\El(a)$, codes for the four type formers, and a witness that,
for every $a,b:U$, the map
$\mathsf{idToEquiv}:(a=b)\to\Eq(\El(a),\El(b))$ is an equivalence
\cite{AP}.
Path induction defines this map by sending $\mathsf{refl}_a$ to the
identity equivalence of $\El(a)$.
For $a:U$, a family of codes $c:\El(a)\to U$, and $t,u:\El(a)$,
the four code operations satisfy the following judgmental decoding rules.
\begin{equation}\label{eq:judgmental}
\begin{aligned}
 \El(\widehat{\mathbf1})&\equiv\mathbf1,&
 \El(\widehat{\Sigma}(a,c))&\equiv\textstyle\sum_{x:\El(a)}\El(c(x)),\\
 \El(\widehat{\Id}(a,t,u))&\equiv\Id_{\El(a)}(t,u),&
 \El(\widehat{\Pi}(a,c))&\equiv\textstyle\prod_{x:\El(a)}\El(c(x)).
\end{aligned}
\end{equation}
We specify each operation in its generic parameter context and obtain
its instances by substitution. An \emph{exact code} for a type $\Gamma\vdash A$
in this universe is a term $\Gamma\vdash a:U$ with $\El(a)\equiv A$.
A model has \emph{enough univalent universes}, or
simply \emph{enough universes}, if, for every finite list of types
$\Gamma_j\vdash A_j$ in possibly different contexts, there is a single
strict universe with an exact code for each $A_j$ in context $\Gamma_j$~\cite{AP}.

Let $\C$ be the ordinary category of these models. Its objects satisfy
the existence condition on universes. Its homomorphisms strictly preserve the
specified contextual and type-theoretic structure, including pairing and
the chosen dependent sum eliminator.
A \emph{marking} of $M\in\C$ is a choice of a strict universe $u$ in $M$.
A \emph{marked model} is a pair $(M,u)$. Write $\A$ for the category
of marked models. Its homomorphisms also strictly preserve the base,
decoder, four code operations and univalence witness of that universe.

An internal homotopy between $f,g:\Gamma\to\Delta$ is a lift of $(f,g)$
through the projection of the identity telescope over $\Delta\times\Delta$.
For each component of $\Delta$, the path runs from the corresponding
entry of $f$, transported along the preceding paths, to the corresponding
entry of $g$ \cite{KL}.
The homotopy category of contexts has substitutions modulo internal
homotopy as its morphisms.
In $\C$ and $\A$, let $W$ consist of the homomorphisms inducing an
equivalence on the homotopy categories of contexts. Write
$\X=\C[W^{-1}]$ for the $\infty$-categorical localization, universal
among functors from $\C$ to $\infty$-categories that send $W$ to
equivalences.
The type- and term-lifting criterion up to equivalence characterizes
$W$ \cite{KL}. In particular, strict lifting of
types and terms suffices. A homomorphism $F:M\to N$ lifts types strictly
if, for every context $\Gamma$ of $M$ and every $B\in\Ty_N(F\Gamma)$,
there is an $A\in\Ty_M(\Gamma)$ with $FA=B$. It lifts terms strictly
if, for each fixed $A\in\Ty_M(\Gamma)$, every term of $FA$ over
$F\Gamma$ equals $Fa$ for some term $a$ of $A$ over $\Gamma$
\cite{KL}.

Write $\operatorname{Ctx}(M)$ for the ordinary category of contexts of
$M$ and $\lambda_M\colon\operatorname{Ctx}(M)\to LM$ for its
$\infty$-categorical localization at the internal homotopy equivalences.
Thus $LM$ contains the contexts of a single model,
and $\X$ has models as its objects.
For a strict universe $u$ in $M$ with base $U$ and decoder
$\El_u$, write $p_u$ for the image under $\lambda_M$ of the display
$(1.U).\El_u\to 1.U$, where $1$ is the empty context.
Once the universe structure $u$ on the code type $U$ is fixed, we also
write $\El_U$ for its decoder. For two strict universes with code types
$U$ and $V$, an \emph{exact code map} is a function $j:U\to V$ such that
$\El_V(j(a))\equiv\El_U(a)$ in context $a:U$.

We shall use the fact that the specified function-extensionality rule
makes $\mathsf{happly}$ an equivalence. For a family of contractible types
with centers $c_x$, the pointwise contractions give paths $c_x=g(x)$ for
every section $g$. Applying the specified operator $\mathsf{ext}$ to
these paths gives a path $(\lambda x.\,c_x)=g$. Thus the product is
contractible with center $\lambda x.\,c_x$. For a dependent function $f$, the product
of the singletons $\sum_{y:B(x)}(fx=y)$ is consequently contractible.
Taking pointwise projections gives an equivalence from this product to
$\sum_{g:\prod_x B(x)}\prod_x(fx=gx)$, with inverse given by pointwise
pairing. On a section of the product, the inverse homotopy follows by
applying $\mathsf{ext}$ to the pointwise paths \eqref{eq:sum-eta}.
For the composite on $\sum_{g:\prod_x B(x)}\prod_x(fx=gx)$, apply sum
induction. On a pair $(g,h)$, the composite returns
$(\lambda x.\,g(x),\lambda x.\,h(x))$, which is judgmentally equal to
$(g,h)$ by product $\eta$. The total map from
$\sum_g(f=g)$ induced by $\mathsf{happly}$ is a map between contractible
types over the same function type. It is therefore an equivalence on
each fiber, as required.

\begin{proposition}\label{prop:forward}
Context localization induces a functor $L:\X\to\T$.
The localized decoder $p_u$ of each strict universe $u$ is a
closed univalent classifier.
\end{proposition}
\begin{proof}
The context category with its display fibrations and internal
equivalences is a fibration category, using composites of displays
and their isomorphic copies as fibrations \cite{KL}. Fibrant
slices present slices of its localization, and the specified dependent
product on displays induces the slice right adjoint to pullback
\cite{Kapulkin}. In particular, a strict homomorphism
preserves derived finite limits as well as dependent products and their
evaluation maps. A weak equivalence induces an equivalence of these
localizations by Cisinski's criterion for exact functors of fibration
categories~\cite{Cisinski}.

For $f:A\to B$, Apol and Petrowitsch~\cite{AP} use the left and right
inverse data
\[
 \mathsf{LInv}(f)=\sum_{g:B\to A}(g\circ f=\id_A),
 \qquad
 \mathsf{RInv}(f)=\sum_{h:B\to A}(f\circ h=\id_B).
\]
The equalities are paths in the respective function types. By function
extensionality, the type of contractions of the fibers of $f$ is
equivalent to $\mathsf{LInv}(f)\times\mathsf{RInv}(f)$.
The comparison preserves the underlying function. For $\id_A$, the left
and right inverse data it produces agree with the canonical pair because
the type of such data is a proposition. By path induction, the composite of
our $\mathsf{idToEquiv}$ with this comparison is homotopic to the
identity-to-equivalence map of Apol and Petrowitsch. By $ri=\id$ and
\eqref{eq:sum-eta}, pairing identifies each sum display in the inverse
data and in the total type of equivalences with the corresponding composite
of projections in the localized slice. The localized decoder is therefore
univalent.

In the generic context $a:U,\,b:\prod_{x:\El_u(a)}U$, the $\Sigma$-code
decodes judgmentally to $\sum_{x:\El_u(a)}\El_u(bx)$. Its localized
display therefore represents the composite of the two generic displays.
By the slice adjunction,
a map from $X$ to the localized generic context amounts to a code over
$X$ and a second code over the family decoded by the first. Thus every
composable pair in $S_{p_u}$ is a pullback of the generic pair up to
equivalence, and the pulled-back $\Sigma$-code classifies its composite.
The $\Pi$-code gives closure under dependent products~\cite{AP}.
The unit code classifies $\id_1$. In the generic context of two elements
of one decoded type, reflexivity identifies the identity display,
after localization, with the diagonal of the decoder. Its
identity code thus supplies $\Delta_{p_u}\in S_{p_u}$.

Fix an arrow $\Gamma\to\Delta$ in $LM$. Write its source and target as
telescopes. In each nonempty telescope, repeatedly replace the last two
entries by their dependent sum until a single closed type remains.
Each pairing map is an equivalence
after localization by \eqref{eq:sum-eta}. For the empty telescope, use the
unit point, an equivalence by unit elimination. Let $A$ and $B$ be the
resulting closed types for the source and target, respectively, and let
$k:\Delta\to 1.B$ be the induced map from the original codomain.
The cocycle description of mapping spaces~\cite{Low} represents the
resulting arrow from $1.A$ to $1.B$ by a span
$1.A\xleftarrow{w} Z\xrightarrow{g}1.B$ with $w$ a trivial fibration.
Since every context is cofibrant~\cite{AKL}, $w$ admits a section $s$,
and the substitution $f=g\circ s$ represents the arrow.
Over $b:B$, the type $\sum_{x:A}\Id_B(fx,b)$ presents its homotopy
fiber. Sum and path induction identify its total context with $1.A$
over $1.B$ after localization. Pulling this display back along $k$
gives a display map of $M$ over $\Delta$ representing the original arrow.
Given a finite list of arrows of $LM$, choose a display representing
each arrow as above. Since $M$ has enough universes, the corresponding
types have codes in a single strict universe. After localization, these
codes classify the original arrows. This proves the
assertions and the functorial statement follows from the universal
property of localization.\qed
\end{proof}

\begin{theorem}[Internal language theorem]\label{thm:main}
Context localization is an equivalence $L:\X\simeq\T$. For any
prescribed $M,N\in\C$, it induces an equivalence of spaces
\begin{equation}\label{eq:unmarked-main}
 \Map_{\X}(M,N)\ \xrightarrow{\ \simeq\ }\
 \Fun_{\lcc}(LM,LN)\core .
\end{equation}
For a small full subcategory $K\subset\T$, there is a reconstruction $R:K\to\X$
with a natural equivalence $\epsilon:LR\simeq\mathrm{incl}_K$.
Let $j:J\to\X$ be a small diagram such that $Lj:J\to\T$ factors through
$K$. We also write $Lj$ for its corestriction $J\to K$. The space of
pairs consisting of a natural equivalence and a compatibility homotopy
\begin{equation}\label{eq:natural-unit}
 \eta_j:j\simeq RLj,\qquad
 (\epsilon Lj)\circ L\eta_j\simeq\id_{Lj}
\end{equation}
is contractible.
\end{theorem}

We prove the theorem at the end of Section~\ref{sec:prescribed} by
comparing prescribed models with their reconstructions.

For $M\in\C$, choose a small full subcategory $K\subset\T$ containing
$LM$ and a reconstruction $R$ on $K$ as in the theorem. Then $M$ is
equivalent to the reconstructed model
$A_{LM}=R(LM)$ in the localization of strict models with enough
universes. For a small diagram $j:J\to\X$ whose localization takes values
in $K$, the theorem supplies a compatible natural equivalence
$\eta_j:j\simeq RLj$. Its component at each vertex $a\in J$ gives
$j(a)\simeq R(Lj(a))$.

For marked models $(M,u)$ and $(N,v)$, Corollary~\ref{cor:marked-correspondence}
identifies the mapping space with the union of components of
$\Fun_{\lcc}(LM,LN)\core$ represented by functors $F$ for which
$F p_u\simeq p_v$ in the arrow category of $LN$. It also shows that every
elementary $\infty$-topos $\E$ with a specified closed univalent
classifier $p$ is realized by a marked model.
To construct an inverse to $L$, we first realize diagrams
indexed by small ordinary categories using telescopes of finite-rank codes
in simplicial presheaves.

\section{Strict realization of diagrams}\label{sec:mixed-realization}

Let $I$ be a small ordinary category, $I_r\subset I$ a full sieve, and
$I_s$ the full subcategory on the remaining objects. Write $NI$ for the
ordinary nerve of $I$, whose $n$-simplices are functors $[n]\to I$,
where $[n]$ is the ordered category $0<\cdots<n$.
Consider a strict diagram $M_\bullet:I_r\to\C$, a coherent diagram $E:NI\to\T$, and a
natural equivalence $e:LM_\bullet\simeq E|_{NI_r}$. For $i\in I_r$, we use the
contexts, types, terms, and operations of the prescribed model $M_i$.
For $i\in I_s$, the families over $\Gamma\in E_i$ are the arrows in $E_i$
with codomain $\Gamma$.

\begin{theorem}\label{thm:comparison-construction}
These data admit a strict diagram $P:I\to\C$, a strict natural transformation
$\nu:P|_{I_r}\to M_\bullet$ whose components lift types and terms strictly,
and a natural equivalence $\epsilon:LP\simeq E$ together with a homotopy
of natural transformations
\[
  \epsilon|_{NI_r}\simeq e\circ L\nu .
\]
For every arrow $\alpha$ of $I$, if $E(\alpha)$ is an equivalence,
then $P(\alpha)\in W$.
\end{theorem}

We construct $P$ from telescopes of finite-rank codes and complete the proof
at the end of Section~\ref{sec:finite-coverage}, where we verify that
each telescope model has enough universes.

When $I_r=\varnothing$, the theorem gives a strict diagram $P$ whose
context localization is naturally equivalent to $E$.
For $I=J\times(0\to1\leftarrow2)$, take the two outer copies of $J$ as
the sieve. Two strict diagrams $M^0_\bullet,M^2_\bullet:J\to\C$ with specified
equivalences from their localizations to $E':NJ\to\T$ then give a
zigzag of strict diagrams
\begin{equation}\label{eq:mixed-strict-zigzag}
 M^0_\bullet\ \longleftarrow\ P_{\bullet,0}\ \longrightarrow\
 P_{\bullet,1}\ \longleftarrow\ P_{\bullet,2}\ \longrightarrow\ M^2_\bullet .
\end{equation}
All four natural transformations are objectwise in $W$. For $b=0,2$,
the composite $LP_{\bullet,b}\to LM^b_\bullet\simeq E'$ using the specified
equivalence is homotopic, as a map of diagrams, to
$LP_{\bullet,b}\to LP_{\bullet,1}\simeq E'$.

\subsection{Gluing types and terms}

Let $j:NI_r\hookrightarrow NI$ be the sieve inclusion and let $C_r$
be the diagram $i\mapsto N\operatorname{Ctx}(M_i)$ on $NI_r$. Context
localization followed by $e$ gives a natural transformation $C_r\to j^*E$. Using right Kan
extension $j_*$, form the pullback in $\Fun(NI,\mathrm{Cat}_\infty)$
\[
                      G=E\times_{j_*j^*E}j_*C_r .
\]
On the sieve, full faithfulness of $j$ identifies $G$ with $C_r$.
At each $k\in I_s$, both right Kan extensions are terminal, since
there is no arrow from $k$ to the sieve. Thus $G_k$ identifies with
$E_k$ by the projection $G\to E$. Call an arrow $\alpha:i\to k$ mixed if
$i\in I_r$ and $k\in I_s$. Its transition functor is
$E_\alpha\circ e_i\circ\lambda_{M_i}$. The pullback in the functor
category supplies the composition coherences. Let $\B\to N(I^\op)$ be the cartesian unstraightening of
$G$. Define $H_i\in\Psh(\B)$ by $H_i(k,z)=\operatorname{Hom}_I(i,k)$.
With $y$ the Yoneda functor, the relative Yoneda functor is
\[
 r_i:G_i\longrightarrow\Psh(\B)_{/H_i},\qquad x\longmapsto(y(i,x)\to H_i).
\]
For $\alpha:i\to k$, precomposition gives $h_\alpha:H_k\to H_i$.
The mapping space formula in the cartesian fibration is
\begin{equation}\label{eq:mixed-yoneda}
 y(i,x)(k,z)\simeq
 \coprod_{\alpha:i\to k}\Map_{G_k}(z,G_\alpha x).
\end{equation}
At the test object $(k,z)$, the structure map $y(i,x)\to H_i$ sends
each summand $\Map_{G_k}(z,G_\alpha x)$ to its index $\alpha:i\to k$.
Writing $1_i$ for the terminal object of $G_i$, we have
$r_i(1_i)\simeq\id_{H_i}$. Moreover, $r_i$ is fully faithful in the
slice over $H_i$, and $h_\alpha^*r_i\simeq r_kG_\alpha$, with all
composition coherences. Indeed, a map over $H_i$ between two such
representables is in the summand indexed by $\id_i$.

Define $d:S\to T$ in $\Psh(\B)$. For $i\in I_r$, the map $d(i,\Gamma)$
sends $(a,t)$ to $a$, where $a$ is a type over $\Gamma$ in $M_i$ and $t$
is a term of $a$. At a semantic vertex $i\in I_s$, take
$T(i,\Gamma)=((E_i)_{/\Gamma})\core$, and let $S(i,\Gamma)$ be the space of pairs $(p,s)$,
where $p$ is an arrow with
codomain $\Gamma$ and $s$ is a section of $p$.
For a mixed transition $\alpha:i\to k$, an arrow $(k,z)\to(i,\Gamma)$
over $\alpha^\op$ corresponds by \eqref{eq:mixed-yoneda} to a map
$g:z\to G_\alpha\Gamma$. Restriction sends a type $a\in\Ty_{M_i}(\Gamma)$ to the display
$g^*(G_\alpha(\Gamma.a)\to G_\alpha\Gamma)$ over $z$, and a term $t$
of $a$ to the induced section $g^*(G_\alpha t)$.
To see that these restrictions are coherent, let $D$ denote the diagram
of arrows of spaces on $\B^\op$ obtained by taking semantic families
and their sections over the image of every context under $G\to E$.
Its transition maps use the functors of $E$ followed by pullback.
Write $j_r$ for the inclusion in $\B^\op$ of the full subcategory
on the tests $(i,\Gamma)$ with $i\in I_r$, and $D_r$ for the diagram
$(a,t)\mapsto a$ on those tests. Localization gives a
natural map $D_r\to j_r^*D$, since it takes the chosen comprehension
squares to pullback squares and their term sections to the induced
sections \cite{Kapulkin,KL}. These tests form a sieve, so the same
right Kan extension construction gives
$d=D\times_{j_{r*}j_r^*D}j_{r*}D_r$ as a diagram of arrows of spaces.
For a code $a:y(i,\Gamma)\to T$, there is a pullback identification
\begin{equation}\label{eq:mixed-comprehension}
 y(i,\Gamma)\times_T S\simeq y(i,\Gamma.a).
\end{equation}
For $i\in I_r$, $\Gamma.a$ is the context extension specified by the
type $a$. At a semantic vertex, it is the domain of the arrow over
$\Gamma$ represented by the code $a$.
At $(k,z)$, the summand indexed by $\alpha$ parametrizes pairs
$(g,s)$, where $g:z\to G_\alpha\Gamma$ and $s$ is a section of the
display pulled back along $g$.
This description identifies both the display projection and the generic
term. It also shows that iterated extensions compute the parameters
of dependent operations on every representable test.

\begin{lemma}\label{lem:mixed-weak}
The family $d$ supports coherent unit, dependent sum, dependent product,
intensional identity, and function-extensionality operations. On tests
over $I_r$, they recover the specified operators with their term rules.
\end{lemma}
\begin{proof}
A parameter for an operation consists of successive choices of codes,
terms, and codes over their displays. Its space over a representable is
computed by \eqref{eq:mixed-comprehension} and the exponential
adjunction in a slice. Thus a construction natural on generalized
elements of such a parameter specifies the generic operation.

Here is the extension argument used below. In $\B^\op$, the tests over $I_r$
form a sieve with inclusion $j_r$. For a map $V\to D$ of diagrams of
spaces which is an equivalence on tests over $I_s$, the square comparing
this map with $j_{r*}j_r^*V\to j_{r*}j_r^*D$ is cartesian. At a test over $I_r$,
this follows from full faithfulness of $j_r$, and at a semantic test, both right Kan
extensions are terminal. For each section of $j_r^*V\to j_r^*D$, the
space of sections of $V\to D$ extending it is contractible.
This argument applies on the category of elements of any parameter.
Let $\iota$ be the full inclusion of the
semantic tests in that category. If $V_s\subseteq\iota^*V$ is the
subfunctor consisting of the components satisfying a given property,
then the solutions satisfying it on every semantic restriction form
$V\times_{\iota_*\iota^*V}\iota_*V_s$. Here $\iota_*$ is right Kan
extension along $\iota$, and the map from $V$ is the restriction unit.
Membership in this subfunctor is a proposition.

For sums, let $Z\to X$ be the composite of the two input displays.
Choose a sum code with display $D\to X$, maps $i:Z\to D$ and $r:D\to Z$
over $X$, and a homotopy $H:ri\simeq\id_Z$ over $X$. Require $i$ to
be an equivalence on semantic tests. On tests over $I_r$, take the
specified sum and pairing, with $r$ given by the projections.
Judgmental $\beta$ gives $ri=\id_Z$, so take the constant homotopy for $H$.
The path \eqref{eq:sum-eta} gives an internal homotopy from $ir$ to the
identity over the base. Consequently, each mixed transition sends $i$
to an equivalence.
At a semantic parameter, \eqref{eq:mixed-comprehension} represents $Z$
by the two-step context extension. The space of sum codes equipped with
an equivalence $i$ from $Z$ is contractible in the slice core. For
each such $i$, precomposition with $i$ is an equivalence of mapping
spaces into $Z$ over $X$. Its fiber at $\id_Z$, the space of pairs
$(r,H)$, is therefore contractible. The sieve argument extends the choices
prescribed on tests over $I_r$.

Now include a motive $C$ over $D$ and a branch $t$ over $Z$ in the
parameter. A solution is a section of $C$ together with a path from
its restriction along $i$ to $t$. At a semantic parameter, restriction
along $i$ is an equivalence of section spaces, so its fiber at $t$ is
contractible. On tests over $I_r$, the specified dependent eliminator
and its judgmental computation give the solution. Applying the same
sieve argument on this enlarged parameter gives a coherent eliminator
with its computation path.

For products, write $p:Y\to X$ and $q:Z\to Y$ for the
two represented input displays. For $i\in I_r$, let $w:W\to X$ represent
the display of the product type chosen in $M_i$. Generic application gives
a map $W\times_X Y\to Z$ over $Y$. Under the adjunction
$p^*\dashv\Pi_p$, it corresponds to a map $w\to\Pi_p(q)$ in the
presheaf slice over $X$.
At each test object $(k,z)$, it suffices to check the induced map on
fibers over every point $x\in X(k,z)$. The relative Yoneda formula
\eqref{eq:mixed-yoneda} groups these points by the arrow $\alpha:i\to k$.
By \eqref{eq:mixed-comprehension}, maps to the target are sections of
the second display over the first extension. The indicated transpose
sends a term to its application. When the target $k$ of $\alpha$ lies in $I_r$, this is the
bijection given by the judgmental product $\beta,\eta$ rules. When $k\in I_s$,
the comparison is given by the derived adjunction and its evaluation map.
Localization of the display adjunction induces the dependent-product
adjunction in $LM_i$~\cite{Kapulkin}. For a mixed arrow $\alpha:i\to k$,
the equivalence $e_i:LM_i\simeq E_i$ and the transition functor
$E_\alpha:E_i\to E_k$ preserve dependent products and their evaluation
maps. For a semantic product parameter $(p,q)$, choose a code together
with an equivalence over $X$ from its display to $\Pi_p(q)$. The space of
such choices is contractible since it consists of points with a path
to a specified point in a slice core. The same calculation on each summand
shows that the dependent product is representable. By Yoneda,
the comparison over $X$ is therefore determined by its value on the identity
of the representing object. Explicitly, for a semantic display $a\to b$, the pullback
of $r_i a\to r_i b$ at a test indexed by $\alpha:i\to k$ and a map
$z\to E_\alpha b$ is represented by
$(k,z\times_{E_\alpha b}E_\alpha a)$. Evaluation at a further test
verifies this using finite-limit preservation. Maps over $r_i a$ out
of the pullback are thus computed in $(E_k)_{/E_\alpha a}$ by Yoneda.
The adjunction there gives exactly the claimed section space.
The extension argument now applies.

For identity formation on a type $A$ over $\Gamma$, a solution consists of
a code over the two-endpoint extension and a reflexivity term $r(x)$ at
coincident endpoints. Require the map $(\gamma,x)\mapsto(\gamma,x,x,r(x))$
from $\Gamma.A$ to the total context of the proposed identity family to
be an equivalence on semantic tests. By the path-object factorization, the
reflexivity map of the prescribed model becomes an equivalence after localization
\cite{KL}. On a semantic parameter, the solution is an arrow identified,
via its reflexivity map over both endpoints, with the diagonal of the
given family. Such pairs form a contractible space. For the unit over a
semantic base $X$, choose a display $D\to X$ with a section $X\to D$ that
is an equivalence. For $i\in I_r$, use the specified unit type and its point.
By unit elimination, this point becomes an equivalence after localization. For identity
elimination, fix a motive on the entire identity extension and its
given term on reflexivity. A solution is a section together with the
path identifying its restriction with the given term. On semantic
tests, this is a homotopy fiber of restriction along an equivalence
and is contractible. On tests over $I_r$, use the specified eliminator and
computation. The same argument applies to elimination at the unit point.

Finally, take the specified function-extensionality operator and its
propositional computation at reflexivity together. In a semantic context,
let $p:A\to\Gamma$ and $q:B\to A$ be the two displays. The adjunction
$p^*\dashv\Pi_p$ identifies paths between sections of $\Pi_p(q)$ with
paths between their transposes. Since the identity display represents
the diagonal of $q$, the latter paths form the space of sections
over $A$ of the pointwise identity family. This comparison is induced by
evaluation and holds after every base change into $\Gamma$, so
$\mathsf{happly}$ is an equivalence. For $P=\prod_{x:A}B(x)$,
precomposition with $\mathsf{happly}$ identifies the operator type with
$\prod_{f,g:P}\bigl((f=g)\to(f=g)\bigr)$. Evaluation at
$(f,f,\mathsf{refl}_f)$ gives an equivalence to $\prod_{f:P}(f=f)$
by based path induction. By function extensionality and product $\eta$, a
computation witness amounts to a path from the operator's value at
reflexivity to $f\mapsto\mathsf{refl}_f$. The type of operators equipped
with such a witness is therefore equivalent to the homotopy fiber of
evaluation over $f\mapsto\mathsf{refl}_f$, which is contractible.
This extends the prescribed operator and its computation witness to
every semantic parameter context. All
extensions are sections on the entire category of parameters, so
they include the coherences for iterated substitution.\qed
\end{proof}

\subsection{A tower of universes}
\label{sec:ambient-tower}

To give strict codes for the fibers of $d$, we use a tower of universes
in which dependent sums and products preserve any common rank bound on
their inputs. We construct the tower for an arbitrary presheaf base.

Let $B$ be a small simplicial category with Kan mapping spaces. Write
$\mathcal P$ for the category of simplicial presheaves on $B$ with its
injective model structure. It is a type-theoretic model topos
\cite{Shulman}, and its cofibrations are monomorphisms.
It presents $\Psh(B)$, the $\infty$-category of space-valued presheaves
on the $\infty$-category presented by $B$.
The size of a presheaf is its total number of simplices over all objects
of $B$. When measuring the size of $B$, we count its objects and the
simplices in all its mapping spaces. Let $\kappa$ be a regular cardinal greater than both
$\aleph_0$ and the size of $B$. Then every presheaf of total size less
than $\kappa$ is $\kappa$-presentable. Conversely,
every presheaf is the $\kappa$-filtered union of its subpresheaves of
size less than $\kappa$, so $\kappa$-presentability implies this size bound.
An arrow $Y\to X$ is relatively $\kappa$-presentable
if $A\times_X Y$ is $\kappa$-presentable for every map $A\to X$ from a
$\kappa$-presentable object $A$ \cite{Shulman}.

\begin{lemma}\label{lem:ambient-tower}
Given a set of initial data in $\mathcal P$, there are strongly
inaccessible cardinals $\kappa_0<\kappa_1<\cdots<\Omega$ and fibrant
univalent universes $\pi_n:\widetilde U_n\to U_n$ and
$\pi_\Omega:\widetilde U_\Omega\to U_\Omega$ with the following properties.
\begin{enumerate}
\item At each cardinal $\kappa$ in the tower, the universe classifies
the relatively $\kappa$-presentable injective fibrations. Given such a
fibration $Y\to X$ and a monomorphism $i:A\hookrightarrow X$, every
cartesian square classifying $i^*Y\to A$ in that universe extends to a
cartesian square classifying $Y\to X$. Its maps on the base and total
object restrict to the two prescribed maps. The universe bases form a
chain of subobjects of $U_\Omega$, with generic displays obtained by
restriction.
\item The generic classifying squares for dependent sums and dependent
products at $U_\Omega$ restrict to generic classifying squares at every
$U_n$. A code $c:X\to U_\Omega$ has \emph{rank at most $n$} if it
factors through $U_n\hookrightarrow U_\Omega$. If both input codes have
rank at most $n$, then their dependent sum and their dependent product
also have rank at most $n$ under the respective operations at $U_\Omega$.
\item The initial data have total size below $\kappa_0$. After constructing
the rank-$n$ universe, fix a set of auxiliary objects from that stage.
We may then choose $\kappa_{n+1}$ larger than their total size.
\end{enumerate}
\end{lemma}

\begin{proof}
Let $\mathbb F$ be Shulman's notion of fibred structure for injective
fibrations. Its \emph{local representability} means that, for each arrow
$f:Y\to X$, there is an object over $X$ such that, for every $g:Z\to X$,
lifts of $g$ to that object correspond naturally to $\mathbb F$-structures
on $g^*f$. Its \emph{relative acyclicity} means that whenever $f$ admits
an $\mathbb F$-structure and $i:A\hookrightarrow X$ is a cofibration,
every prescribed $\mathbb F$-structure on $i^*f$ extends to one on $f$
\cite{Shulman}.
Let $\mathbb F^\kappa$ be its restriction to relatively
$\kappa$-presentable morphisms. Choose the cardinals above the bounds for
Shulman's universe construction. Given a structured family over $A$,
apply Shulman's relative factorization~\cite{Shulman} to its classifying
morphism from the representable presheaf of $A$ to the stack $\mathbb F^\kappa$.
It factors through the representable presheaf of an object $U$. The first
factor is induced by a cofibration $A\hookrightarrow U$. The second is an
acyclic fibration to the stack. The isomorphism between the composite and the original
classifying map identifies the given structured family over $A$ with the
pullback of the generic family over $U$ along $A\hookrightarrow U$.
The forgetful map from $\mathbb F^\kappa$ to the pseudofunctor of
relatively $\kappa$-presentable injective fibrations is an acyclic fibration
by relative acyclicity. Its composite with the second factor gives the
claimed extension of classifying squares~\cite{Shulman}.
Shulman's argument for fibrancy and univalence applies to the resulting
universe at each chosen rank~\cite{Shulman}.

At rank zero, take $A$ to be the initial object. At rank $n+1$, apply
the relative construction to the structured generic family
$\pi_n:\widetilde U_n\to U_n$ using the larger bound $\kappa_{n+1}$.
Choose this bound to exceed the total size of that family and the specified
auxiliary objects. Finally, choose a strongly inaccessible
$\Omega$ greater than every $\kappa_n$. On the union of the bases,
the colimit of the cartesian chain of generic families carries the
induced $\mathbb F^\Omega$-structure and restricts to the given structured
families \cite{Shulman}. Apply the same relative construction
to this family. Transport along its cartesian isomorphisms to take the
finite-stage displays to be the restrictions of $\pi_\Omega$.

For an ambient classifying fibration $\pi:\widetilde U\to U$, write
$\El(a)$ for its fiber at $a:U$. Let $D_U=\sum_{a:U} U^{\El(a)}$ be
the common parameter object for dependent products and sums
($U^\Pi=U^\Sigma$ in~\cite{KLS}). A map $X\to D_U$ specifies a code
$a:X\to U$ and a second code $b:X\times_U\widetilde U\to U$, where
the pullback is taken along $a$. The cartesian
identifications and the monomorphisms on codes make $D_{U_n}$ subobjects
of $D_{U_\Omega}$. Indeed, each of the two input maps has at most one
factorization through $U_n$. Over $D_{U_\Omega}$, take the composite
of the two generic displays, or the dependent product of the second
along the first. Denote this fibration by $Z\to D_{U_\Omega}$.
Composition and dependent product commute with pullback up to the
canonical isomorphism. Thus the restriction of $Z$ to $D_{U_n}$ is
relatively $\kappa_n$-presentable by closure of the small fibrations
under the operation \cite{Shulman}. The same holds
at $\Omega$.

We choose the generic $\Sigma$- and $\Pi$-codes to agree strictly across
ranks by extending their classifying squares. For either operation,
classify the restriction of $Z$ over $D_{U_0}$ at rank zero. Following
Shulman's construction of universe embeddings~\cite{ShulmanReedy}, classify
the restriction over $D_{U_{n+1}}$ at rank $n+1$, prescribing the preceding
square over $D_{U_n}$ followed by the universe inclusion. These cartesian
squares agree on the base and on the total object. They therefore
assemble into a cartesian square over $\bigcup_n D_{U_n}$, since
pullback preserves unions in a presheaf topos. The extension property
along $\bigcup_n D_{U_n}\hookrightarrow D_{U_\Omega}$ now gives a square
classifying $Z$, as in the realignment argument for cumulative codes~\cite{GSS}.
Over each $D_{U_n}$, it is the chosen rank-$n$ square followed by the
inclusion into $\pi_\Omega$.
Substitution of parameters into this single square
gives an operation preserving each common rank bound on its inputs,
with its generic decoding isomorphism \cite{KLS}.\qed
\end{proof}

\subsection{Strict operations on finite-rank codes}
\label{sec:bounded-codes}

Choose a small locally Kan simplicial category presenting $\B$ over
$I^\op$. For example, apply simplicial rigidification to its simplicial
map to $N(I^\op)$, compose with the counit to the discrete enrichment
of $I^\op$, and apply the product-preserving Kan replacement
$\mathrm{Ex}^\infty$ to hom objects. For this choice of base, $\mathcal P$ presents $\Psh(\B)$.
Every object is cofibrant since the cofibrations are monomorphisms.
At each object $(k,z)$, the value $H_i(k,z)$ is the set
$\operatorname{Hom}_I(i,k)$, regarded as a discrete simplicial set.
Each $H_i$ is fibrant because maps into it factor through objectwise
connected components and an injective trivial cofibration induces a
bijection on components at every object. The maps $h_\alpha$ compose
strictly. Present $d$ by a
fibration $d_0:S_0\to T_0$ of fibrant objects.

For $i\in I_r$, let $u$ range over the strict closed univalent
universes of $M_i$. At each semantic vertex, take representatives $u$ of
the closed univalent classifiers in $E_i$. For each $u$ with base $U$,
choose a fibrant representative $B_u\to H_i$ of $r_i(1.U)$ if $i\in I_r$
and of $r_i(U)$ if $i\in I_s$. Since $H_i\simeq y(i,1_i)$,
Yoneda gives $\Map(H_i,T_0)\simeq T(i,1_i)$. Choose a base code
$\beta_u:H_i\to T_0$ representing the literal type $U$ if $i\in I_r$
and the arrow $U\to1_i$ if $i\in I_s$. Fix the resulting identification
$\beta_u^*S_0\simeq B_u$ over $H_i$ and the map $B_u\to T$ representing
the decoder.

Apply Lemma~\ref{lem:ambient-tower}, choosing $\kappa_0$ above the total
size of this set of data, the $H_i$, $d_0$, and the simplicial indexing
category. At each finite stage $n$, define
\begin{equation}\label{eq:mixed-triples}
 Q_n=\sum_{b:T_0}\sum_{c:U_n}
     \Eq\big((S_0)_b,(\widetilde U_n)_c\big),
 \qquad \widetilde Q_n=Q_n\times_{U_n}\widetilde U_n .
\end{equation}
A point of $Q_n$ records a family coded by $T_0$, a rank-$n$ universe
code for its strict presentation, and an equivalence between their
decoded families.
The fiberwise equivalence object is fibrant over $T_0\times U_n$, so
$Q_n\to T_0\times U_n$ is a fibration. Since $T_0$ and $U_n$ are fibrant,
both product projections are fibrations. Composing gives fibrations
$Q_n\to T_0$ and $Q_n\to U_n$.
At stage zero, choose a cartesian square exhibiting $d_0$ as a pullback of $\pi_0$.
Its base map $a:T_0\to U_0$ and induced isomorphism
$\theta:S_0\xrightarrow{\cong}a^*\widetilde U_0$
over $T_0$ give the section $s:T_0\to Q_0$ defined by
$s(b)=(b,a(b),\theta_b)$, with $\theta_b$ viewed as an equivalence.
The universe inclusions extend this classification to every later stage.
At each generalized element $b$ of $T_0$, the space of codes equipped
with an equivalence from $(S_0)_b$ to their decoding is therefore
inhabited and is contractible by univalence. Thus $Q_n\to T_0$ is a
trivial fibration.

For each $u$, choose $b_{u,n}:B_u\to Q_n$ together with a path from its
composite with $Q_n\to T_0\simeq T$ to the decoder $B_u\to T$.
Factor the graph of $b_{u,n}$ over $H_i$ as
\[
 B_u\ \lhook\joinrel\xrightarrow{\sim}\ B'_{u,n}\
              \twoheadrightarrow H_i\times Q_n .
\]
Choose $\kappa_{n+1}$ above the sizes of these factorizations for all
vertices and all $u$, and above the sizes of the rank-$n$ classifying
objects and triples. After all finite stages, choose $\Omega$ as in
Lemma~\ref{lem:ambient-tower} and define $Q_\Omega,\widetilde Q_\Omega$
by \eqref{eq:mixed-triples} using $\pi_\Omega$.
The same argument at $\Omega$ shows that $Q_\Omega\to T_0$ is a trivial fibration.
Pullback along $U_n\hookrightarrow U_\Omega$ identifies
the equivalence objects by base change for the chosen fiberwise path
objects and dependent products. Use the cartesian isomorphisms to
identify $Q_n$ with the inverse image of $U_n$ in $Q_\Omega$.
The third coordinate gives an equivalence
$Q_n\times_{T_0}S_0\simeq\widetilde Q_n$ over $Q_n$.

In the split model of $\widetilde Q_\Omega\to Q_\Omega$, a type over $X$ is an
actual map $c:X\to Q_\Omega$ in $\mathcal P$. Its context extension is
the chosen pullback $X.c=X\times_{Q_\Omega}\widetilde Q_\Omega$, and its terms
are sections of the projection $X.c\to X$. Substitution along
$\sigma:Y\to X$ sends $c$ to $c\circ\sigma$. We say that $c$ has rank
at most $n$ if it factors through $Q_n\hookrightarrow Q_\Omega$, and has
\emph{finite rank} if such an $n$ exists.

\begin{lemma}\label{lem:mixed-split}
The split model of $\widetilde Q_\Omega\to Q_\Omega$ carries the specified strict
operations. If the input type codes factor through $Q_n\hookrightarrow Q_\Omega$,
then so does the output type code. The comparison with $d$ carries the term operators to
those of Lemma~\ref{lem:mixed-weak}.
\end{lemma}
\begin{proof}
For each operation, the generic parameter object in $\mathcal P$ is fibrant
and represents the corresponding parameter object in the presheaf
$\infty$-category. Here pullbacks of fibrations compute homotopy pullbacks,
and dependent product along a fibration is right Quillen~\cite{Shulman}.
At the generic parameter $V$ for a sum, let $Z\to V$ be the composite of
the two input displays. The third coordinate of \eqref{eq:mixed-triples}
identifies these inputs with the coherent ones. Represent the sum code
of Lemma~\ref{lem:mixed-weak} by $b:V\to T_0$ and put $D=b^*S_0$.
In the slice over $V$, choose representatives $i:Z\to D$, $r:D\to Z$
and $H:ri\simeq\id_Z$ of the coherent data. The objects $D,Z$ are
fibrant and cofibrant in the slice. Their mapping spaces are Kan, and
endpoint evaluation on the path space of $\Map_{/V}(Z,Z)$ is a Kan
fibration, so $H$ can be chosen with the indicated endpoints.
Write $P_VZ$ for the fiberwise simplicial path object of $Z$, with
endpoints $e_0,e_1$. Define
\[
  D'=D\times_{r,Z,e_0}P_VZ,\qquad
  j(z)=(i(z),H_z),\qquad \rho(d,\gamma)=e_1(\gamma).
\]
The projection $q:D'\to D$ is a trivial fibration, being a pullback of
$e_0$. Its section $s'(d)=(d,\mathrm{const}_{r(d)})$ is an equivalence.
The identities $qj=i$ and $\rho j=\id_Z$ hold strictly. Thus $q$
identifies the two pairing arrows up to equivalence under $Z$, and
$j$ is a split monomorphism, hence a cofibration.

Let $V_n\hookrightarrow V$ be the parameter for pairs of input codes
in $Q_n$. This is a subobject since both input maps have at most one
factorization through $Q_n$. Over $V_n$, the composite $Z$ is relatively
$\kappa_n$-presentable, and $D$ is a pullback of the rank-zero family
$d_0$. The formation of $D'$ commutes with base change. After pullback
to a $\kappa_n$-presentable object over $V_n$, both displays have total
size below $\kappa_n$. Their finite pullbacks and the vertical cotensor
by $\Delta^1$ have this bound as well, since each
$\Delta^m\times\Delta^1$ has finitely many nondegenerate simplices.
Hence $D'\to V$ restricts to a relatively $\kappa_n$-presentable
fibration on $V_n$. The same argument over $V$ shows that $D'\to V$
is a relatively $\Omega$-presentable fibration.
By Lemma~\ref{lem:ambient-tower}, classify $D'$ over $V_0$ at rank zero
and then over each $V_{n+1}$ at rank $n+1$, extending the preceding
cartesian square on both the base and the total object. Extend the
square on $\bigcup_n V_n$ to one over $V$ at rank $\Omega$. This gives
$c:V\to U_\Omega$ and a cartesian isomorphism
$\theta:D'\cong c^*\widetilde U_\Omega$. The sum code in
\eqref{eq:mixed-triples} has coordinates $b,c,\theta s'$, the last
equipped with its equivalence data. It restricts to $Q_n$ over $V_n$.
Transport $j$ along $\theta$ to define pairing on the decoded display,
which we identify with $D'$ below. Its comparison with $D$ is given by
$q$, the inverse to $s'$ up to homotopy, and takes $j$ to $i$.

In $\mathcal P/V$, put $F=V\times\widetilde Q_\Omega$ and
$U=V\times Q_\Omega$, both with their projections to $V$. The map
$F\to U$ is induced by $\widetilde Q_\Omega\to Q_\Omega$.
Consider the map of slice exponentials
\[
 \Phi:F^{D'}\longrightarrow B:=U^{D'}\times_{U^Z}F^Z .
\]
The object $B$ parametrizes a motive on $D'$ and a branch along $j$.
Since $j$ is a cofibration between fibrant objects, $\Phi$ is a
fibration with fibrant target~\cite{NU}. The
comparison of the generic families in \eqref{eq:mixed-triples} and the
equivalence of pairing arrows given by $q$ transport the coherent
eliminator with its computation path to a homotopy section of $\Phi$.
Mapping out of the cofibrant object $B$ gives a Kan fibration, whose
strict fiber at $\id_B$ represents its homotopy fiber there. Choose a
strict section in the component of the transported eliminator. For each
motive $C$ on $D'$ and term $t$ of $j^*C$, this section gives a term
$\mathsf{split}_{C,t}$ of $C$ with $j^*(\mathsf{split}_{C,t})\equiv t$.

For the generic product parameter $V$, write $p$ and $q$ for the first
and second input displays and $Z\to V$ for $\Pi_p(q)$. The ambient product
operation of Lemma~\ref{lem:ambient-tower} gives a code $c:V\to U_\Omega$ and a
cartesian isomorphism from $Z$ to the decoded family. The coherent
operation gives a first coordinate $b$ with an equivalence from its
family to $Z$ identifying application. Represent $b$ by a map
$V\to T_0$. The composite $b^*S_0\simeq Z\cong c^*\widetilde U_\Omega$
determines a component of the space of sections of the fiberwise
equivalence object. Choose a strict section in this component. Such representatives
exist since mapping out of a cofibrant object takes a fibration of
fibrant objects to a Kan fibration. This gives all three coordinates.
Use the cartesian isomorphism for the strict term rules, including
product $\beta$ and $\eta$. Its compatibility with the specified term
operators is precisely the choice of the third coordinate. For inputs
of rank at most $n$, the second coordinate lies in $U_n$, which implies
the claimed factorization of the triple.

For identity formation, choose the first coordinate supplied over the
two-endpoint parameter and follow it by $s:T_0\to Q_0$. Represent
its generic reflexivity by an actual term in the prescribed component.
In the slice over the type parameter, write $a:A\to R$ for the generic
reflexivity inclusion. The first endpoint projection is a left inverse
to $a$. Thus $a$ is a monomorphism and hence a cofibration.
The target of the following map of slice exponentials parametrizes pairs
consisting of a motive on $R$ and a term of its restriction to $A$.
\[
 \widetilde Q_\Omega^{R}\longrightarrow
 Q_\Omega^{R}\times_{Q_\Omega^{A}}\widetilde Q_\Omega^{A}
\]
Here $Q_\Omega$ and $\widetilde Q_\Omega$ are pulled back to the parameter
slice. This map is a fibration with fibrant target
\cite{NU}. Its derived section from
Lemma~\ref{lem:mixed-weak} includes the computation path. Lifting
that path gives an actual section in the prescribed component and
therefore the judgmental computation rule. The strict unit code is the
composite $1\to T_0\xrightarrow{s}Q_0\hookrightarrow Q_\Omega$, where
the first map represents the coherent unit type.
The generic unit point is a section of the display map and hence a split
monomorphism, so the same lifting argument gives the unit eliminator.
The function-extensionality operator and the witness for
its propositional computation at reflexivity form a single term in the
generic parameter context. Choose a section in the prescribed component
to represent this term. All operations now act on
arbitrary contexts by literal substitution into their generic choices.\qed
\end{proof}

\subsection{Models from telescopes}

A context $\Gamma$ of $P_i$ is a finite telescope rooted at the fibrant
object $H_i$. Write $X_\Gamma=\operatorname{ev}_i(\Gamma)$ for its
evaluation in $\mathcal P/H_i$. A type over $\Gamma$ is a finite-rank
code $c:X_\Gamma\to Q_\Omega$. The extension $\Gamma.c$ evaluates to the
chosen pullback $X_{\Gamma.c}=X_\Gamma\times_{Q_\Omega}\widetilde Q_\Omega$,
and terms of $c$ are sections of $X_{\Gamma.c}\to X_\Gamma$.
Substitutions are maps between the evaluations in the ordinary slice
$\mathcal P/H_i$. By induction on $\Gamma$, \eqref{eq:mixed-comprehension}
and $\id_{H_i}\simeq r_i(1_i)$ give $X_\Gamma\simeq r_i x$ over $H_i$
for some $x\in G_i$.

Call an object $Y\to H_i$ \emph{bounded} if $Y$ has total size below
$\kappa_n$ for some $n$. To see that $X_\Gamma$ is bounded, choose $n$
bounding the ranks of the codes in $\Gamma$. Each display is relatively
$\kappa_n$-presentable. Since $H_i$ has size below $\kappa_0$, induction
on $\Gamma$ gives the size bound $\kappa_n$ for $X_\Gamma$.

For $\alpha:i\to k$, construct the reindexed telescope $P(\alpha)\Gamma$
and the comparison $X_{P(\alpha)\Gamma}\to X_\Gamma$ recursively. At the
root, the comparison is $h_\alpha:H_k\to H_i$. At an extension, compose
the code with the comparison already constructed. The new comparison is
the unique map to the chosen pullback with the indicated base and fiber
coordinates. By induction,
it is cartesian over $h_\alpha$. Its uniqueness proves that the
induced substitutions, and consequently the reindexing of the
telescopes, strictly preserve identities and composition.
Lemma~\ref{lem:mixed-split} gives strict preservation of all operators.

For $i\in I_r$, construct $\nu_i:P_i\to M_i$ on contexts by recursion
on $\Gamma$, together with a comparison
$\theta_\Gamma:X_\Gamma\simeq r_i(\nu_i\Gamma)$ over $H_i$.
At the root, use the terminal context. For an extension by $c$,
$\theta_\Gamma$, the equivalence $Q_\Omega\simeq T$, and Yoneda give
\[
 \Map(X_\Gamma,Q_\Omega)\simeq
 \Map(y(i,\nu_i\Gamma),T)\simeq\Ty_{M_i}(\nu_i\Gamma).
\]
Let $c'$ be the image of $c$ in $\Map(y(i,\nu_i\Gamma),T)$, and let
$a\in\Ty_{M_i}(\nu_i\Gamma)$ be the corresponding type. Choose a path
$\gamma$ from $c'$ to the Yoneda representative of $a$. The space of such
paths is contractible because $\Ty_{M_i}(\nu_i\Gamma)$ is discrete.
Put $\nu_i(\Gamma.c)=(\nu_i\Gamma).a$.
Use $\gamma$, the third coordinate of \eqref{eq:mixed-triples}, and
\eqref{eq:mixed-comprehension} to compare the entire comprehension
squares. The induced $\theta_{\Gamma.c}$ identifies both the projection
and the generic term. With these data, its space of choices is
contractible by the pullback property. On substitutions, conjugate by
the comparisons and apply the Yoneda equivalence
\[
 \Map_{/H_i}(r_i x,r_i z)\simeq
                   \operatorname{Hom}_{\operatorname{Ctx}(M_i)}(x,z).
\]
The Yoneda equivalence respects composition, and the hom-set on the
right is discrete. Thus normalization preserves composition of
substitutions strictly. Terms are
likewise evaluated in the discrete fibers of $S\to T$ on tests over $I_r$.
By naturality of the maps to $T$, normalization commutes strictly with
substitution on codes. On a context extension, the induced map is the
specified reindexing map because its projection and generic term are
the prescribed ones. For sums, the comparison in the proof of
Lemma~\ref{lem:mixed-split} sends the strict pairing to the prescribed
pairing on tests over $I_r$. The strict section of $\Phi$ chosen there
lies in the component of the prescribed dependent eliminator.
Discreteness thus gives exactly the pairing and
$\mathsf{split}$ specified in $M_i$. The other term operators, including the
identity and unit eliminators and the function-extensionality data,
agree with their specified values in $M_i$ for the same reason.

For $\alpha:i\to k$ in $I_r$, compare $\theta_{P(\alpha)\Gamma}$ with
the pullback of $\theta_\Gamma$ along $h_\alpha$, using the cartesian
comparison on evaluations and $h_\alpha^*r_i\simeq r_kG_\alpha$
from \eqref{eq:mixed-yoneda}. For the empty telescope, both comparisons
are maps from $\id_{H_k}$ to $r_k(1_k)$ in the slice over $H_k$.
Since $r_k(1_k)$ is terminal in this slice, the space of such maps is
contractible. At the next step, the first coordinates normalize to equal
types and the two comprehension comparisons have the same base and
generic term. Thus the normalized contexts are equal and conjugation
agrees on substitutions. This proves strict naturality of $\nu$.
Every type of $M_i$ over $\nu_i\Gamma$ lifts to a code $X_\Gamma\to Q_0$,
since $Q_0\simeq T$ and $Q_0$ is fibrant. For an already chosen $c$, any term of its
normalization gives a homotopy section of its decoded fibration over
$X_\Gamma$. Mapping out of $X_\Gamma$ takes that fibration to a Kan fibration, so
the section lifts to an actual term with the given normalization.
Thus $\nu_i$ lifts types and terms strictly.

Each representable test over $H_i$ determines an arrow $i\to k$.
If $i\in I_s$, then $k\in I_s$ because $I_r$ is a sieve.
The chosen identity display, with its reflexivity, therefore represents
the diagonal. For each $x\in E_i$, lifting the code of $x\to1$ to $Q_0$
gives a length-one telescope representing $r_i x$.

\begin{proposition}\label{prop:semantic-slice}
At a semantic vertex $i$, evaluation of telescopes identifies the
localization of the contexts of $P_i$ with $E_i$. These identifications
are natural on any full subdiagram of semantic vertices.
\end{proposition}

\begin{proof}
Here $G_i=E_i$. Write $F_\alpha=E_\alpha$ for a semantic transition.
The replete image of $r_i$ is closed under finite limits. Indeed, at
a test $(k,z)$ on the summand indexed by $\alpha:i\to k$, the value of $r_i x$ over
$\alpha$ is $\Map_{E_k}(z,F_\alpha x)$. The functors $F_\alpha$ preserve
finite limits, and each representable mapping-space functor preserves
limits. Each $X_\Gamma$ is a bounded fibrant object of $\mathcal P/H_i$
in this replete image.

Conversely, let $Y\to H_i$ be a bounded fibrant representative of
$r_i x$. Write $b:H_i\to T_0$ for the code representing $x\to1$ at the
terminal semantic context. Choose $n$ so that $Y$ and $H_i$ have total
size below $\kappa_n$, and let $c:H_i\to U_n$ be the base map of a
cartesian square classifying $Y\to H_i$. For the third coordinate in
\eqref{eq:mixed-triples}, use
the composite $b^*S_0\simeq r_i(x)\simeq Y\cong c^*\widetilde U_n$
over $H_i$. To represent this coordinate by a section, take the
fiberwise equivalence object of the two fibrations
over $H_i$. Its projection is a fibration, so the derived section over
the cofibrant $H_i$ is represented by an actual section. The resulting
length-one telescope has total object isomorphic over $H_i$ to $Y$.

Evaluation is fully faithful on ordinary substitutions since these are
all maps between the evaluated objects over $H_i$. For a length-one
target telescope with total object $Y$, the diagonal
$Y\to Y\times_{H_i}Y$ factors as reflexivity followed by the identity
display. Reflexivity is an equivalence in $\Psh(\B)_{/H_i}$, so the
space of sections of the identity display pulled back along a pair of
maps to $Y$ represents paths between these maps in the slice mapping
space. Existence of a homotopy section
is equivalent to existence of a section, by cofibrancy of the source
and fibrancy of the display over it. Transporting by the isomorphism
to a length-one presentation gives the same test for each target.
A substitution therefore admits an internal homotopy inverse precisely
when its evaluation is a homotopy equivalence between fibrant-cofibrant
objects of $\mathcal P/H_i$. Hence evaluation identifies the relative
category of contexts up to equivalence with the full relative category
$\mathcal R^b_i$ of bounded fibrant objects in the replete image.

Let $\mathcal R_i$ be the full subcategory of $\mathcal P/H_i$ on the
fibrant objects representing $r_i(x)$ for some $x\in E_i$.
The slice model structure makes each of $\mathcal R_i$ and $\mathcal R^b_i$
a category of fibrant objects. In either category, a pullback along a fibration computes the
derived pullback and stays in the replete image by finite-limit closure.
For factorization, use the usual mapping-path factorization in the
simplicial slice, with the vertical cotensor by $\Delta^1$. The middle
object is weakly equivalent to the source. The pullbacks and these
cotensors preserve a common inaccessible size bound. Weak equivalences,
fibrations and terminal objects are inherited from the slice.

The inclusion $\mathcal R^b_i\to\mathcal R_i$ is exact. All objects here
are cofibrant in the slice, so a trivial fibration onto one of them has
a section in the corresponding full category. Brown's homotopy category
is consequently computed by maps modulo right homotopy, and the same
vertical path objects compute homotopies in the two categories. Every
$Y\in\mathcal R_i$ represents $r_i(x)$ for some $x\in E_i$. The
rank-zero construction gives a bounded fibrant representative of $r_i(x)$
weakly equivalent to $Y$. The inclusion thus
induces an equivalence on homotopy categories. Cisinski's criterion
makes it a Dwyer--Kan equivalence~\cite{Cisinski}. Finally, the
cocycle formula for mapping spaces in a category of fibrant objects
computes maps from $X$ to $Y$ by spans $X\xleftarrow{w}Z\to Y$ in which
$w$ is a trivial fibration \cite{Low}. For
$X,Y\in\mathcal R_i$, each such ambient $Z$ belongs to $\mathcal R_i$
by repleteness. The cocycle category and its morphisms are therefore
the same in $\mathcal R_i$ and in the full fibrant slice. This identifies
the localization with the full replete image, which is equivalent to
$E_i$ by relative Yoneda.

If a telescope evaluates to $X\to H_i$, its reindexing along
$\alpha:i\to j$ evaluates to the pullback along $h_\alpha:H_j\to H_i$.
Since $X\to H_i$ is a fibration, this square computes the derived pullback.
Pasting the comprehension squares gives the comparison for
a composite. Equivalently, evaluation defines a functor between the
Grothendieck constructions carrying cartesian arrows to cartesian
arrows. These comparisons pass to the localizations since reindexing
preserves weak equivalences between fibrant objects. By straightening,
the cartesian Yoneda identifications $h_\alpha^*r_i x\simeq r_jF_\alpha x$
give a natural equivalence of diagrams.\qed
\end{proof}

Evaluation is coherent on the entire diagram. Before localization, the
evaluated telescope functors into the replete images of $r_i$ commute
with reindexing by their cartesian comparison maps. Strict composition
of the comparisons supplies the higher coherent identifications.
Via the fully faithful $r_i$, these replete images form the diagram
$G$ by \eqref{eq:mixed-yoneda}. Compose with $G\to E$. For
$i\in I_r$, the normalization comparison $\theta$ identifies the composite
with $\nu_i$ followed by context localization and $e_i:LM_i\simeq E_i$. At a
semantic vertex, it is the preceding evaluation. Each sends the
context weak equivalences to equivalences, so the diagram factors
through objectwise context localization. The functor
$\mathcal D\mapsto(\mathcal D,\mathcal D\core)$ from $\infty$-categories
to relative $\infty$-categories is right adjoint to localization.
This adjunction acts pointwise on $I$-diagrams.
The resulting factorization gives the natural equivalence
$\epsilon:LP\simeq E$ once the universe condition on $P$ has
been established. On the sieve, the normalization comparisons $\theta$
are compatible with reindexing, so they descend to the homotopy
$\epsilon|_{NI_r}\simeq e\circ L\nu$.

\subsection{One universe for finitely many types}
\label{sec:finite-coverage}

\begin{lemma}\label{lem:mixed-coverage}
Given finitely many types $\Gamma_j\vdash A_j$ in $P_i$, there is a single
strict closed univalent universe with code type $U$ and terms
$\Gamma_j\vdash a_j:U$ such that $\El_U(a_j)\equiv A_j$ for every $j$.
\end{lemma}
\begin{proof}
For a universe or classifier $u$ at vertex $i$ and a rank $n$, use the
graph factorization of Section~\ref{sec:bounded-codes}. Write
$\ell:B_u\to B'_{u,n}$ for its trivial cofibration and
$g:B'_{u,n}\to Q_n$ for the $Q_n$-component of its fibration, so
$g\circ\ell=b_{u,n}$. By the choice of $\kappa_{n+1}$, the fibration
$B'_{u,n}\to H_i$ is a pullback of the universe fibration $\pi_{n+1}$.
Let $a:H_i\to U_{n+1}$ be the base map of the classifying square. To give
the fibration a code $H_i\to Q_{n+1}$, take $\beta_u$ and $a$ as its
first and second coordinates. For the third coordinate, take the composite
$\beta_u^*S_0\simeq B_u\xrightarrow{\ell}B'_{u,n}\cong a^*\widetilde U_{n+1}$
over $H_i$.
Let $D\to H_i$ be the chosen split display of this code. The classifying
square gives an isomorphism $\phi:D\xrightarrow{\cong}B'_{u,n}$ over $H_i$.
With $\iota_n:Q_n\hookrightarrow Q_\Omega$ the inclusion, the code for
the decoder is $\delta=\iota_n\circ g\circ\phi:D\to Q_\Omega$. Its restriction along
$\phi^{-1}\circ\ell:B_u\to D$ equals $\iota_n\circ b_{u,n}$.
For $i\in I_r$, normalization therefore gives the literal base
and original decoder of $u$, since
the comparison of the whole comprehension square uses the specified
third coordinate to identify the generic term. At a semantic vertex, write
$u:\widetilde U\to U$ for the chosen classifier. Under relative Yoneda,
$D\to H_i$ represents $U\to1_i$, and the pullback display
$D\times_{Q_\Omega}\widetilde Q_\Omega\to D$ along $\delta$ represents $u$.

Put $X_j=\operatorname{ev}_i(\Gamma_j)$ and choose $n$ so that each type
code $A_j:X_j\to Q_\Omega$ factors as $\iota_n\circ c_j$ for a map
$c_j:X_j\to Q_n$. For $i\in I_r$, choose a single strict universe
$u$ in $M_i$ and, for each $j$, a $u$-code that decodes judgmentally to
$\nu_i(A_j)$. At a semantic vertex, the source
and target of each display lie in the replete image of the relative
Yoneda functor $r_i$. By full faithfulness, we may view these displays
as arrows of $E_i$. Proposition~\ref{prop:joint} gives a single closed
univalent classifier $u$ for this finite list. For each $j$, either
construction gives a map $h_j:X_j\to B_u$ over $H_i$ and a path from
$b_{u,n}\circ h_j$ to $c_j$. For $i\in I_r$, the path comes from literal decoding in
$\Ty_{M_i}(\nu_i\Gamma_j)$. At a semantic vertex, it comes from the
classifying equivalence in the slice core. In the slice over $H_i$,
the map of mapping spaces
\[
 \Map_{/H_i}(X_j,B'_{u,n})\longrightarrow
 \Map_{/H_i}(X_j,H_i\times Q_n)
\]
is represented by a Kan fibration of simplicial sets. Lifting the
path supplies a map $t_j:X_j\to B'_{u,n}$ over $H_i$ with
$g\circ t_j=c_j$. The corresponding code term is represented by
$\phi^{-1}\circ t_j:X_j\to D$. Reindexing the decoder gives
\[
  \delta\circ(\phi^{-1}\circ t_j)
  =\iota_n\circ g\circ t_j
  =\iota_n\circ c_j=A_j .
\]
This equality of maps $X_j\to Q_\Omega$ gives judgmental decoding for
each type in the list.

For closure under a constructor, take its generic parameter telescope
for codes in $D$ and their decodings. For example, for a
product, the parameters are a code for the first input and a function
from its decoding to the codes for the second input. Unit has no
inputs, and identity takes a code and two elements of its decoding.
The universe base $D\to H_i$ has a code in $Q_{n+1}$. The type codes
of the decoded inputs are reindexings of $\delta$ and hence factor
through $Q_n$. By Lemma~\ref{lem:mixed-split}, the resulting type code
also factors through $Q_n$. It remains to find an exact code for this
type in $D$. For $i\in I_r$, normalizing
this type gives the result of applying the specified operation of $M_i$
to the normalized inputs. The corresponding code operation of $u$ gives
a term in that context classifying this result.
In the semantic case, the evaluation of the parameter telescope is
representable by \eqref{eq:mixed-comprehension}. The unit display is a
pullback of $\id_1$. For sums, let $j_\Sigma$ be the strict pairing and
$i_\Sigma$ the coherent pairing. The trivial fibration $q$ from the
strict sum display to the coherent one satisfies $q\circ j_\Sigma=i_\Sigma$
by the construction in Lemma~\ref{lem:mixed-split}. At a semantic parameter,
$i_\Sigma$ is an equivalence by Lemma~\ref{lem:mixed-weak}, so $j_\Sigma$
is an equivalence as well.
The sum display therefore belongs to $S_u$ by closure under
composition and repleteness. Closure under dependent products gives the
product display. For two elements of one
decoded type, their identity display is a pullback of the relative diagonal
$\Delta_u:\widetilde U\to\widetilde U\times_U\widetilde U$, which belongs
to $S_u$ by Definition~\ref{def:target}. The same Kan lifting
argument, now on the generic parameter, yields a code operation with
the required literal decoding equation. Substitution gives that
equation in every context.

Finally, form the type asserting univalence of the decoder. For $i\in I_r$,
its normalization is the assertion for $u$, and the term-lifting
property of $\nu_i$ supplies its witness. At a semantic vertex, the
identity display of the code type represents the diagonal
$\Delta_U:U\to U\times U$. Over $U\times U$, the sums, products, and
identities already identified interpret the family of equivalences
between the two decoded fibers.
By the path-space characterization of univalence in \eqref{eq:classifying},
applied to $u$ at the generic pair of codes, the canonical map from this
identity family to the family of equivalences is an equivalence.
The interpretation of $\mathsf{idToEquiv}$ and this canonical map both
restrict along reflexivity to the family of identity equivalences.
Since the reflexivity map is an equivalence in the slice over $U\times U$,
the two maps are homotopic in that slice.
This gives a homotopy section of the type asserting univalence, represented
by an actual section. This proves the lemma.\qed
\end{proof}

The preceding lemma shows that each telescope model $P_i$ has enough
univalent universes. We can now finish the proof of the strict realization theorem.

\begingroup
\theopargself
\begin{proof}[of Theorem~\ref{thm:comparison-construction}]
Lemma~\ref{lem:mixed-coverage} places the strict telescope models in
$\C$. For $i\in I_r$, $\nu_i:P_i\to M_i$ lifts types and terms
strictly, so $\nu_i\in W$ by the lifting criterion of
Section~\ref{sec:definitions}.
The transition maps of $P$ preserve the specified operations, including
the dependent sum eliminator, by substitution into their generic choices.
Having enough universes is a condition on objects, so the strict transition
maps just constructed are morphisms of $\C$. Together, the normalization
comparisons on $I_r$ and the semantic evaluations give a natural equivalence $\epsilon:LP\simeq E$
whose restriction to $NI_r$ is homotopic to $e\circ L\nu$.
If $E(\alpha)$ is an equivalence, naturality of $\epsilon$ implies
that $L(P(\alpha))$ is an equivalence. Hence $P(\alpha)$ induces an
equivalence on homotopy categories of contexts and belongs to $W$.\qed
\end{proof}
\endgroup

\section{Reconstruction and the internal-language theorem}
\label{sec:prescribed}\label{sec:semantic-diagrams}

The empty-sieve case of Theorem~\ref{thm:comparison-construction}
realizes semantic diagrams indexed by ordinary categories. To
reconstruct a diagram indexed by an arbitrary small $\infty$-category
$K$, we apply this case to the category of simplices of $K$ and descend
along the last-vertex map.

\begin{theorem}\label{thm:semantic-diagrams}
For every small $\infty$-category $K$ and every $D:K\to\T$, there is
a diagram $R_D:K\to\X$ with an equivalence $L R_D\simeq D$ in
$\Fun(K,\T)$.
\end{theorem}

\begin{proof}
When $K=NI$ for a small ordinary category $I$, apply
Theorem~\ref{thm:comparison-construction} to $D$ with $I_r=\varnothing$.
It gives a strict diagram $P:I\to\C$ and a natural equivalence $LP\simeq D$.
The image of $P$ in $\X$ is the required diagram $R_D$.

For general $K$, take a small quasicategory representing it. Write
$J=\Delta/K$ for the category of its simplices and
$\ell:NJ\to K$ for the last-vertex map. Applying the construction for ordinary
indexing categories to $D\ell$ gives a strict diagram $S_D:\Delta/K\to\C$.
Let $v$ be a morphism of $J$ represented by $u:[m]\to[n]$ with $u(m)=n$.
Then $\ell(v)$ is an identity. By $LS_D\simeq D\ell$, $S_D(v)$ induces an equivalence of
localized context categories and therefore of their homotopy categories.
Thus $S_D(v)\in W$. In particular, this holds for the inclusion of the
last vertex of each simplex. Joyal's delocalization theorem identifies
$K$ with the localization of $NJ$ at the last-vertex-preserving morphisms
\cite{Stevenson}. The last vertices of $\sigma$ and $\tau$ agree for
every such $v:\sigma\to\tau$. Composing the last-vertex inclusion into
$\sigma$ with $v$ gives the one into $\tau$, so inverting these inclusions
already inverts $v$.
The image of $S_D$ in $\X$ therefore descends along $\ell$ to $R_D$,
with $R_D\ell$ naturally equivalent to that image.
Precomposition with $\ell$ is fully faithful on functor
$\infty$-categories into $\T$, so the comparison over $NJ$
descends to $L R_D\simeq D$.\qed
\end{proof}

To prove Theorem~\ref{thm:main}, take $K\subset\T$ to be a small
full subcategory with inclusion
$D:K\hookrightarrow\T$. Use the strict diagram $S_K=S_D:\Delta/K\to\C$
constructed from $D\ell$ in the proof of Theorem~\ref{thm:semantic-diagrams}.
Let $R=R_D$ be the descent of its image in $\X$ along the last-vertex map $\ell$.
For $A,B\in K$, use $\epsilon:LR\simeq D$ to identify $LRA$ with $A$
and $LRB$ with $B$. Then $f\mapsto R(f)$ is a homotopy section of the
map $\Map_{\X}(RA,RB)\to\Map_{\T}(A,B)$ induced by $L$.
We next compare each prescribed model $M$ with $R(LM)$. We construct this
comparison naturally in strict homomorphisms and then descend it to the
localization.

\begin{lemma}\label{lem:comparison-unit}
Let $C_0\subset\C$ be a small ordinary subcategory, let $W_0$ be its
class of arrows in $W$, and let $i:C_0[W_0^{-1}]\to\X$ be the induced
functor. Choose a small full subcategory $K\subset\T$ containing $LM$
for every $M\in C_0$. For the reconstruction
$(R,\epsilon)$ on $K$ of Theorem~\ref{thm:semantic-diagrams}, there
is a natural equivalence $\eta:i\simeq RLi$ and a homotopy
$(\epsilon Li)\circ L\eta\simeq\id_{Li}$.
\end{lemma}
\begin{proof}
Choose a quasicategory for $K$ and a simplicial map $f:NC_0\to K$
for context localization on $C_0$. Set $J=\Delta/NC_0$.
The last-vertex map $NJ\to NC_0$ is the nerve of an ordinary functor
$\ell_0:J\to C_0$. Use $\ell_0$ and $\Delta/f$ to form the following
two strict $J$-diagrams.
\[
    M^0_\bullet:\ J\xrightarrow{\ell_0} C_0\lhook\joinrel\longrightarrow\C,
    \qquad
    M^2_\bullet:\ J\xrightarrow{\Delta/f}\Delta/K
                              \xrightarrow{S_K}\C .
\]
Here $\Delta/f$ sends a simplex $\sigma$ of $NC_0$ to the simplex
$f\circ\sigma$ of $K$.
Naturality of the last-vertex map and $\epsilon$ give
$LM^2_\bullet\simeq LM^0_\bullet$. Apply
Theorem~\ref{thm:comparison-construction} to the cospan
$LM^0_\bullet\xrightarrow{\id}LM^0_\bullet\xleftarrow{\simeq}LM^2_\bullet$,
prescribing $M^0_\bullet$ and $M^2_\bullet$ at its two endpoints.
The four maps of \eqref{eq:mixed-strict-zigzag} give an equivalence
between the endpoint diagrams after localization in $\X$.
Both endpoint diagrams send last-vertex arrows in $J$ to
equivalences. Since restriction along the last-vertex localization is
fully faithful, the natural equivalence descends to $NC_0$. Both diagrams
there invert $W_0$, so the universal property of $C_0[W_0^{-1}]$ gives
$\eta_0:i\simeq RLi$.

For compatibility with the specified $\epsilon$, form the natural
automorphism $\alpha=(\epsilon Li)\circ L\eta_0$ of $Li$. Fullness of
$K$ makes this an automorphism in $\Fun(C_0[W_0^{-1}],K)$.
Define $\eta=R(\alpha^{-1})\circ\eta_0$. Naturality of $\epsilon$ gives
$(\epsilon Li)\circ L\eta\simeq\alpha^{-1}\circ\alpha\simeq\id_{Li}$.
In particular, at $C_0=\{M,\id_M\}$, the strict
zigzag compares $M$ with the value of $S_K$ on the vertex $LM$.
This value represents the prescribed reconstruction $R(LM)$.\qed
\end{proof}

\begin{lemma}\label{lem:finite-hammocks}
Let $M,N$ be objects of $\C$. For each small ordinary subcategory
$C_0\subset\C$, put $W_0=W\cap\operatorname{Mor}(C_0)$. Every map from
a finite simplicial set to a Kan model of $\Map_{\X}(M,N)$ factors up to
homotopy through $\Map_{C_0[W_0^{-1}]}(M,N)$ for some such $C_0$
containing $M,N$. One $C_0$ suffices for finitely many such maps.
\end{lemma}
\begin{proof}
Let $H$ be the hammock mapping complex from $M$ to $N$ in $(\C,W)$, so
that $\mathrm{Ex}^{\infty}H$ is a Kan model for $\Map_{\X}(M,N)$ \cite{DK}.
For a finite simplicial set $A$, every map $A\to\mathrm{Ex}^{\infty}H$
factors through $\mathrm{Ex}^k H$ for some finite $k$. The resulting map
corresponds by adjunction to a map $\mathrm{Sd}^k A\to H$ involving only
finitely many hammocks. Each consists of a finite grid. Take the
subcategory generated by the objects and arrows of these grids,
with the endpoints and identities included. Their composites form a
set, the backward arrows in the grids lie in the restricted $W_0$,
and the same grids give the factorization. A finite union of such
generating sets proves the last assertion. Equivalence of Kan models
gives the formulation up to homotopy.\qed
\end{proof}

We now prove the internal language conjecture by applying the comparison
of Lemma~\ref{lem:comparison-unit} to the small subcategories supplied
by Lemma~\ref{lem:finite-hammocks}.

\begingroup
\theopargself
\begin{proof}[of Theorem~\ref{thm:main}]
Set
\[
 X=\Map_{\X}(M,N) \qquad\text{and}\qquad
 Y=\Fun_{\lcc}(LM,LN)\core .
\]
Let $p:X\to Y$ be the map induced by $L$. For any $C_0$ as in
Lemma~\ref{lem:finite-hammocks}, let $K$ be the full subcategory of $\T$
spanned by the images under $L$ of the objects of $C_0$.
Since its objects form a set and its mapping spaces are small, $K$ is
small in the size convention of Section~\ref{sec:definitions}.
Its mapping space from $LM$ to $LN$ is all of $Y$. Use
Lemma~\ref{lem:comparison-unit} and define a map of spaces by
\[
    s:Y\longrightarrow X,\qquad F\longmapsto
                       \eta_N^{-1}\circ R(F)\circ\eta_M .
\]
The compatibility homotopy $(\epsilon Li)\circ L\eta\simeq\id_{Li}$ and
naturality of $\epsilon$ give $p\circ s\simeq\id_Y$.
Let $i_*$ denote the map from $\Map_{C_0[W_0^{-1}]}(M,N)$ to $X$
induced by inclusion. Naturality of $\eta$ gives
$s p\,i_*\simeq i_*$. Thus for any finite collection of maps $t:A\to X$
from finite simplicial sets, we can choose $s:Y\to X$ so that
$ps\simeq\id_Y$ and $spt\simeq t$ for every $t$ in the collection.

The homotopy $p\circ s\simeq\id_Y$ shows that $\pi_0(p)$ is surjective.
For injectivity, let
$x_0,x_1\in X$. Choose $C_0$ so that the image of $i_*$ meets the path
component of each $x_i$. Applying $s$ to a path from $p(x_0)$ to $p(x_1)$
and composing with the two comparison paths gives a path from $x_0$ to $x_1$.
Fix a basepoint $x\in X$. For $n\geq1$, let
$t:(S^n,*)\to(X,x)$ represent a class in the kernel of $p_*$.
For some $C_0$, the underlying map $S^n\to X$ factors up to homotopy
through $\Map_{C_0[W_0^{-1}]}(M,N)$. The homotopy $sp\,i_*\simeq i_*$
then gives a free homotopy from $spt$ to $t$. Since $pt$ is nullhomotopic,
$t$ is freely nullhomotopic, so its based class is zero by change of basepoint.
For surjectivity on $\pi_n$, choose $C_0$ so that the image of $i_*$
meets the path component of $x$. Write $\gamma_*$
for transport along the comparison path from $s(px)$ to $x$. Since
$ps\simeq\id_Y$, the composite $p_*\circ\gamma_*\circ s_*$ acts on
$\pi_n(Y,px)$ by change of basepoint along a loop at $px$.
This composite is an automorphism, so $p_*$ is surjective.
Hence $p$ is an equivalence for every $M,N$. Taking $K$ to be a
point in Theorem~\ref{thm:semantic-diagrams} gives essential
surjectivity. This proves the equivalence of $\infty$-categories.

Finally, for a fixed reconstruction on $K$ and any diagram $j:J\to\X$
as in the theorem, postcomposition by $L$ is fully faithful on functor
$\infty$-categories. Indeed, the space of natural transformations
is the end of the pointwise mapping-space functor, and $L$ induces
an equivalence on each term of this end \cite{GHN}.
The fiber of the map of natural transformation spaces from $j$ to
$RLj$ over $(\epsilon Lj)^{-1}$ is therefore contractible.
A point of this fiber consists of a natural transformation $\eta:j\to RLj$
together with a homotopy $L\eta\simeq(\epsilon Lj)^{-1}$. Since $L$
reflects equivalences at each vertex, $\eta$ is a natural equivalence.
This proves the assertion for higher
simplices as well as for individual models and homomorphisms.\qed
\end{proof}
\endgroup

\section{Marked models}
\label{sec:marked-models}

Let $\T_{\mathrm{univ}}$ be the $\infty$-category whose objects are pairs
$(\E,p)$ with $\E\in\T$ and $p$ a closed univalent classifier in $\E$.
A morphism $(\E,p)\to(\E',q)$ is a locally cartesian closed functor
$F:\E\to\E'$ equipped with an equivalence $F(p)\simeq q$ in $\Fun([1],\E')$.
Equivalently, take the indicated objects and mapping-space components in the
undercategory of $[1]$ in $\mathrm{Cat}_\infty$. This description
specifies all higher simplices of $\T_{\mathrm{univ}}$. To identify the
localized category of marked models with $\T_{\mathrm{univ}}$, we first
realize a prescribed classifier by a marking, then compare
markings whose localized decoders classify the same arrows.

\subsection{Realizing a chosen classifier}
\label{sec:marked-realization}

\begin{lemma}\label{lem:marked-squares}
For closed univalent classifiers $p:\widetilde U\to U$ and $q:\widetilde V\to V$
in $\E$, the space of equivalences
$p\simeq q$ in $\Fun([1],\E)$ is contractible if $S_p=S_q$ and empty
otherwise. A functor $F$ preserving finite limits and dependent products
takes each closed univalent classifier to a closed univalent classifier.
\end{lemma}
\begin{proof}
The space of cartesian squares $p\to q$ is the homotopy fiber of
$d_{q,U}$ in \eqref{eq:classifying} at the object $p$ of $\E_{/U}$.
It is inhabited precisely when $p\in S_q$.
If $S_p=S_q$, choose a cartesian square in each direction. Both
composites belong to contractible spaces of cartesian endomorphisms
containing the identity. Thus every cartesian square $p\to q$ is an
equivalence of arrows. Every equivalence of arrows is cartesian and
identifies their pullback classes, so the space of equivalences is
contractible when $S_p=S_q$ and empty otherwise.

Over $U\times U$, univalence identifies the path family with the family of equivalences between
the decoded fibers. The family of equivalences is constructed from finite
limits and dependent products, using contractibility of fibers. Thus
$F$ carries the canonical path-to-equivalence map for $p$ to the
corresponding map for $F(p)$. It follows that $F(p)$ is univalent.
For sums and products, use the generic parameter
of a code $a$ and a function from its decoding to the object of codes.
Since $F$ preserves finite limits and dependent products, it carries the
generic parameter object and its two input families to their counterparts
for $F(p)$. If $c$ classifies the dependent product of the two
generic families, then $F(c)$ classifies the dependent product of their
images. The same holds for dependent sums. Every composable pair in
$S_{F(p)}$ is, up to equivalence, a pullback of the generic pair for
$F(p)$. Pulling back the classifying squares for the generic composite and
dependent product shows that $S_{F(p)}$ is closed under both operations.
Since $F$ preserves finite limits,
it takes the classifying squares for $\id_1$ and $\Delta_p$ to
classifying squares for the terminal identity and $\Delta_{F(p)}$ in
the target.\qed
\end{proof}

\begin{proposition}\label{prop:marked-realization}
Let $M\in\C$, and let $p$ be a closed univalent classifier in $LM$.
Consider a finite list of types $\Gamma_i\vdash A_i$ of $M$ whose
localized display maps belong to $S_p$. There is a marking of $M$ with
localized decoder equivalent to $p$ and codes decoding judgmentally to
each $A_i$.
\end{proposition}
\begin{proof}
The proof of Proposition~\ref{prop:forward} shows that every arrow of $LM$
is equivalent over its codomain to the localization of a display map of $M$.
We use the following \emph{section principle} for displays.
If the display $\Gamma.A\to\Gamma$ admits a homotopy section after
localization, then $A$ has a term over
$\Gamma$. The fibrant slice presents
$(LM)_{/\Gamma}$ \cite{Kapulkin}. Represent the homotopy section by a span
$\Gamma\xleftarrow{w}Z\xrightarrow{g}\Gamma.A$ over $\Gamma$, with $w$
a trivial fibration. Since $\Gamma$ is cofibrant~\cite{AKL}, $w$ has a
section $s$. Then $g\circ s$ is a section of $\Gamma.A\to\Gamma$, hence
a term of $A$ over $\Gamma$. Applied in a generic
context, this argument produces a single term whose substitutions cover all instances.

As in the proof of Proposition~\ref{prop:forward}, choose a closed type $X$
and an equivalence $e:1.X\simeq\operatorname{cod}(p)$ in $LM$.
Replace $p$ by its pullback along $e$ and choose a display $x:X\vdash D(x)$
representing it over $1.X$. Since $M$ has enough
univalent universes, choose a single strict universe $V$ and codes
$j:X\to V$ and $c_i$ such that $\El_V(j(x))\equiv D(x)$ and
$\El_V(c_i)\equiv A_i$ in their respective contexts. Regard $j$ as a substitution
$1.X\to 1.V$. For each test object, postcomposition with $\lambda_M(j)$
followed by decoding in $V$ gives the decoding monomorphism of $p$.
Since decoding in $V$ is also monic, $\lambda_M(j)$ is monic.
Using the homotopy fibers $\fib_j(a)=\sum_{x:X}\Id_V(jx,a)$, define
\[
 U'=\sum_{a:V}\fib_j(a),\qquad
 \El'(u)=\El_V(\mathsf{pr}_1u).
\]
Sum induction and path induction identify the projection $U'\to V$
with $j$ up to equivalence over $V$. Hence the localized decoder
represents $p$. Since $\lambda_M(j)$
is monic, the identity display between any two members of $\fib_j(a)$ has
contractible fibers over their generic context. The section principle
gives an internal proof that $\fib_j(a)$ is a proposition. The identity rule
for sums, proved by sum and path induction, now identifies paths in $U'$
with paths in $V$ between the first projections.
Univalence of $V$ identifies paths between the projected codes with
equivalences between their decoded types. By path induction, the composite
agrees with the canonical identity-to-equivalence map for $\El'$, so
$\El'$ is univalent.

For products, let $\Gamma$ be the generic context
$u:U',\,v:\prod_{x:\El'(u)}U'$ and form the $V$-code
\[
 c=\widehat\Pi_V\bigl(\mathsf{pr}_1u,
                   \lambda x.\mathsf{pr}_1(vx)\bigr).
\]
Regard $c$ as a substitution $\Gamma\to1.V$ and put $G=\lambda_M(\Gamma)$.
The localized display of $\El_V(c)$ belongs to $S_p$ by closure under
dependent products. Its classification gives a map $a:G\to\lambda_M(1.X)$
and an equivalence over $G$ from $a^*p$ to this display. By univalence
of $V$, the decoding map \eqref{eq:classifying} identifies this equivalence
with a path from $\lambda_M(j)\circ a$ to $\lambda_M(c)$ in
$\Map_{LM}(G,\lambda_M(1.V))$. The map $a$ and this path give a homotopy
section of the localized display of $\fib_j(c)$. The section principle then gives a
term $h:\fib_j(c)$ in the generic context. By the projection rule,
$\El'((c,h))\equiv\El_V(c)$. The decoding rule for the product code $c$
then gives $\El_V(c)\equiv\prod_{x:\El'(u)}\El'(v(x))$.
For the $V$-sum code, localized pairing identifies its decoded display
with the composite of the two generic displays. This composite belongs
to $S_p$ by closure under composition, so the same section argument
gives a code in $U'$. By the projection rule and the decoding rule for
$\widehat{\Sigma}_V$, this code decodes judgmentally to
$\sum_{x:\El'(u)}\El'(v(x))$. For the
$V$-codes $c$ for identity types and the unit, the same argument gives
terms of $\fib_j(c)$ using the diagonal pulled back at the generic
endpoints and the terminal identity display, respectively.
These code operations commute strictly with reindexing
because each is defined by substitution into a fixed generic term.
Finally, apply the same argument to obtain $h_i:\fib_j(c_i)$ in the context of each $c_i$.
The resulting code $(c_i,h_i)$ decodes judgmentally to $A_i$.\qed
\end{proof}

\subsection{Comparing markings by relations}
\label{sec:marked-relation}

Suppose the localized decoders of two markings $u_0,u_1$ on a
model $M$ classify the same arrows. To compare their code operations,
we construct a marked relation model with strict projections to
$(M,u_0)$ and $(M,u_1)$. For a family $R(x,y)$ between two types $A,B$, write
\[
 \mathsf{Bi}(R)=
 \Bigl(\prod_{x:A}\mathsf{isContr}\bigl(\textstyle\sum_{y:B}R(x,y)\bigr)\Bigr)
 \times
 \Bigl(\prod_{y:B}\mathsf{isContr}\bigl(\textstyle\sum_{x:A}R(x,y)\bigr)\Bigr).
\]
A term $h:\mathsf{Bi}(R)$ contracts each total row and each total column
of $R$. The pair $(R,h)$ is a \emph{relational equivalence} between $A$
and $B$~\cite{Bocquet}. Function extensionality makes
$\mathsf{Bi}(R)$ a proposition.

\begin{lemma}\label{lem:marked-relation}
Let $u_0,u_1$ be markings on $M$ whose localized decoders classify
the same arrows. There is a marked model with projections to
$(M,u_0)$ and $(M,u_1)$. Both projections strictly preserve the specified
structure and are weak equivalences. Its underlying model depends functorially on $M$.
\end{lemma}
\begin{proof}
We use the equivalence spans of \cite{KL} in the form of
Bocquet's relational path model \cite{Bocquet}.
A context of $\mathsf{Rel}(M)$ is a formal finite telescope of related
types. The empty telescope evaluates to two empty endpoint contexts and
an empty telescope of relation witnesses. Suppose a context evaluates to
endpoint contexts $\Gamma_0,\Gamma_1$ and a relation telescope
$\rho(\gamma_0,\gamma_1)$. A type over it is a quadruple $(A_0,A_1,R,h)$
with $A_i\in\Ty_M(\Gamma_i)$, a type $R(x,y)$ of $M$ in the combined context
$(\gamma_0,\gamma_1,s:\rho,x:A_0,y:A_1)$, and a term $h:\mathsf{Bi}(R)$
in $(\gamma_0,\gamma_1,s)$. Extension appends $(A_0,A_1,R,h)$ to the
formal telescope. Its evaluation adjoins $x:A_0$ and $y:A_1$ to the
respective endpoints and $r:R(x,y)$ to the relation telescope. Terms
are endpoint terms together with a relation term. A substitution consists
of two endpoint substitutions and a substitution of the evaluated
relation telescopes over that pair. Identities and composition are
simultaneous substitutions in $M$. Reindexing a type acts on all four
fields by substitution.

Write $\star:\mathbf1$ for the specified point. The unit relation is
the constant family $R_{\mathbf1}(x,y)\equiv\mathbf1$ for $x,y:\mathbf1$,
with witness $\star$ at the two unit points. Each total row and column
is $\sum_{z:\mathbf1}\mathbf1$, contracted to $(\star,\star)$ by sum
induction followed by unit elimination on both entries.
Given $R$ as above, let $B_0$ and $B_1$ be families over
$A_0$ and $A_1$, respectively. For each $x:A_0$, $y:A_1$, and $r:R(x,y)$,
let $T(x,y,r,u,v)$ relate $u:B_0(x)$ to $v:B_1(y)$, with a specified
term of $\mathsf{Bi}(T(x,y,r,-,-))$ in context $(x,y,r)$.
For arbitrary $z_i:\sum_{a:A_i}B_i(a)$, abbreviate
$x=\mathsf{pr}_1z_0$, $u=\mathsf{pr}_2z_0$,
$y=\mathsf{pr}_1z_1$, and $v=\mathsf{pr}_2z_1$.
Define the sum and product relations by
\begin{align}
 R_\Sigma(z_0,z_1)&\equiv\sum_{r:R(x,y)}T(x,y,r,u,v), \label{eq:marked-sum}\\
 R_\Pi(f,g)&\equiv\prod_{x:A_0}\prod_{y:A_1}\prod_{r:R(x,y)}T(x,y,r,fx,gy).
 \label{eq:marked-product}
\end{align}
For paths $l:x=x'$ and $m:y=y'$ and witnesses $r:R(x,y)$ and
$r':R(x',y')$, use the relation
\[
 \Id_{R(x',y')}\bigl(\mathsf{transport}_{l,m}(r),r'\bigr).
\]
Here $\mathsf{transport}_{l,m}(r)$ first transports $r$ along $l$ in
$R(-,y)$ and then transports the result along $m$ in $R(x',-)$.
For fixed $z_0$, sum induction gives an equivalence between the total row
of \eqref{eq:marked-sum} and the sum over $q:\sum_{y:A_1}R(x,y)$
of $\sum_{v:B_1(y)}T(x,y,r,u,v)$, where $y=\mathsf{pr}_1q$ and
$r=\mathsf{pr}_2q$. On constructor pairs, the forward map sends
$(y,v,r,t)$ to $(y,r,v,t)$, and the reverse map restores the original
order. Sum induction shows that each composite is homotopic to the
identity on its domain. The base and each fiber are contractible,
so the row is contractible. The same argument with the endpoints
interchanged shows that each total column is contractible.
Given $h:\mathsf{Bi}(R)$, let $c_x$ be the center it assigns to the
row at $x$. Write $e(x)$ and $r_x$ for the two projections of $c_x$.
For each $(y,t)$ in the row at $x$, concatenate the path
$(e(x),r_x)=c_x$ supplied by \eqref{eq:sum-eta} with the contraction
path $c_x=(y,t)$. Projecting the resulting path to $A_1$ sends
$t:R(x,y)$ to a path $e(x)=y$. Transporting $r_x$ along such a
path is inverse up to homotopy by path induction and the identity rule
for sums in the contractible row. The columns identify with fibers of $e$,
so $e$ is an equivalence. Use this graph description for $R$ and each
$T$. For fixed $x$, substitution at the center of the contractible
type $\sum_y R(x,y)$ identifies the inner two products of
\eqref{eq:marked-product} with the relation between $fx$ and $g(ex)$
in the corresponding fiber. By function extensionality, the result is
the graph of the equivalence of section types given by the base and
fiber equivalences. For the path relation, identity elimination on $l$
identifies the total row with the path type between two elements of a
contractible row. Based induction on $m$ gives the column contraction.
Fix these internal constructions as the formation witnesses.

Pairing uses the endpoint pairs and the pair of relation witnesses in
\eqref{eq:marked-sum}. For a related motive $C$ with relation $C_R$
and a related branch $(d_0,d_1,d_R)$, take the specified endpoint
eliminators $e_i(z_i)=\mathsf{split}_{C_i,d_i}(z_i)$. At
$w:R_\Sigma(z_0,z_1)$, the required witness has type
\[
 C_R(z_0,z_1,w,e_0(z_0),e_1(z_1)).
\]
Apply dependent sum induction first to $z_0$, then to $z_1$, abstracting
the later variables in each motive by dependent products. At
$z_0=(x,u)$ and $z_1=(y,v)$, apply sum induction to $w$.
At $w=(r,t)$, the endpoint eliminators compute to their branches, so
$d_R$ has exactly the required type. On these constructor inputs, the
relation component of the eliminator reduces judgmentally to the specified
branch $d_R$ by three applications of the sum computation rule together
with product $\beta$-reduction. This defines the eliminator by terms stable under substitution
and makes both endpoint projections preserve it strictly.
Product abstraction and application use iterated abstraction and
evaluation in \eqref{eq:marked-product}. Their computation and the
three successive applications of judgmental product $\eta$ give the
product rules in the relation component. For dependent identity elimination, abstract the
remaining variables in the motive and perform identity elimination first
on $l$, then on $m$, then on the equality between witnesses. When all three
paths are reflexivity terms, the eliminator computes judgmentally to the chosen branch. Successive
unit eliminations give the unit computation by the same reasoning.

For each type $A$ and family $B$ over $A$, consider the type of pairs
consisting of a function-extensionality operator and a witness of its
propositional computation at reflexivity, as in \cite{KLS}.
This type is contractible. Indeed,
for $P=\prod_{x:A}B(x)$, precomposition with the equivalence $\mathsf{happly}$
identifies the operator type with $\prod_{f,g:P}\bigl((f=g)\to(f=g)\bigr)$.
Evaluation at $(f,f,\mathsf{refl}_f)$ is an equivalence onto
$\prod_{f:P}(f=f)$ by based path induction. By function extensionality
and product $\eta$, a computation witness amounts to a path from the
operator's value at reflexivity to $f\mapsto\mathsf{refl}_f$. The type of
operators equipped with such a witness is therefore equivalent to the
homotopy fiber of evaluation over $f\mapsto\mathsf{refl}_f$, which is
contractible. For each related parameter, the row center at the chosen
left pair gives a related right pair. Transport its relation witness to
the chosen right pair along the contraction. Projecting the witness
interprets the two fields of the extensionality rule. At each endpoint,
the projections of the chosen pair compute to the specified fields by
the sum $\beta$-rules.

The total rows and columns of the context telescope $\rho$ are
contractible, by induction on context extension using $\mathsf{Bi}(R)$.
Both projections lift types and terms strictly. For example, represent
the column at $\delta:\Gamma_1$ by a right-associated dependent sum. Let
$c_\delta$ be its center and write $k\delta,s_\delta$ for its components.
Iterated sum induction gives a path $(k\delta,s_\delta)=c_\delta$, using
unit elimination in the empty case. Composing this path with the column
contraction gives a path from $(k\delta,s_\delta)$ to each $(\gamma,s)$.
A left type $A$ lifts using the right type $A(k\delta)$. Given
$s:\rho(\gamma,\delta)$, projecting the contraction path at $(\gamma,s)$
to its $\Gamma_0$-components gives $c:k\delta=\gamma$.
Here $k\delta=\gamma$ denotes the identity telescope of $\Gamma_0$ at
the substitutions $k\delta$ and $\gamma$, as in Section~\ref{sec:definitions}.
Transport along $c$ in the type $A$ gives a map $A(k\delta)\to A(\gamma)$.
For $x:A(\gamma)$ and $y:A(k\delta)$, take the relation
\[
 R_{\gamma,\delta,s}(x,y)
   :=\Id_{A(\gamma)}\bigl(\mathsf{transport}^{A}_{c}(y),x\bigr).
\]
Transport along $c$ is an equivalence, so its graph has contractible
total rows and columns. For a left term $a$ in an
already given related type, choose the right term from the row center
at $(k\delta,\delta,s_\delta,a(k\delta))$. Transport that center's
witness along the column contraction to obtain a relation witness at
every $(\gamma,\delta,s)$. Reversing endpoints gives the other lifts.
Taking the combined context $(\gamma_0,\gamma_1,s)$ is functorial on
substitutions. Its two projections are objectwise homotopy equivalences by the contraction
of the context rows and columns. After context localization, they
identify the two endpoint functors up to natural equivalence.

To lift the two markings, choose a strict universe $V$ with exact codes
for both generic decoders. For any types $A,B$ in a common context, put
\[
 \RelEquiv_V(A,B)\coloneqq\sum_{t:A\to B\to V}
          \mathsf{Bi}\bigl((x,y)\mapsto\El_V(txy)\bigr).
\]
When $A$ and $B$ have chosen exact $V$-codes, taking row centers induces
an equivalence
\begin{equation}\label{eq:marked-graph}
 \RelEquiv_V(A,B)\ \simeq\ \Eq(A,B).
\end{equation}
For $w:\RelEquiv_V(A,B)$, put $t=\mathsf{pr}_1w$, $h=\mathsf{pr}_2w$,
and let $e(x)$ be the first component of the center of the row
at $x$. The columns are equivalent to the fibers of $e$, so their
contractions show that $e:A\to B$ is an equivalence. Conversely, given
$e:A\simeq B$, let $b:V$ be the chosen code for $B$ and take
$t(x,y)\equiv\widehat{\Id}_V(b,e(x),y)$. The row
and column contractions of this graph supply $h$, giving $(t,h):\RelEquiv_V(A,B)$.
For the composite on $\RelEquiv_V(A,B)$, use sum induction on $w$. In the
case $w=(t,h)$, the fiberwise graph equivalence gives paths of codes by univalence of
$V$, hence a path of functions by extensionality. Since $\mathsf{Bi}(R)$
is a proposition for every relation $R$, the path between the code functions
lifts to a path between the corresponding pairs in $\RelEquiv_V(A,B)$. The other composite agrees
pointwise with the underlying function of $e$. It therefore recovers $e$
by function extensionality, since the type of equivalence witnesses for
a fixed function is a proposition. The graph construction in
\eqref{eq:marked-graph} and the homotopies from the two composites to
their respective identity maps are defined internally from the chosen
exact $V$-codes for $A$ and $B$.

Let $U_i,\El_i$ be the two endpoint code types and decoders. Take the
relation between codes $a:U_0,b:U_1$ to be $\RelEquiv_V(\El_0a,\El_1b)$.
For fixed $a:U_0$, the total row is equivalent to the type of pairs $(b,e)$
with $b:U_1$ and $e:\El_0(a)\simeq\El_1(b)$. Univalence of $U_1$ makes
this a proposition. Since the localized decoders have the same pullback
class, there is a cartesian square from $p_{u_0}$ to $p_{u_1}$. Its map
on bases and its fiberwise equivalences give a homotopy section of the
localized family of total rows over the base of $p_{u_0}$. The section principle
from the proof of Proposition~\ref{prop:marked-realization} gives a center and hence a
contraction. The same argument with the endpoints interchanged shows
that each total column is contractible.
Over $a,b$ and an arbitrary witness $w:\RelEquiv_V(\El_0a,\El_1b)$,
put $t=\mathsf{pr}_1w$ and $h=\mathsf{pr}_2w$. The generic decoder has
endpoints $\El_0a,\El_1b$, relation $\El_V(txy)$, and contraction field $h$.

The code for a type operation uses its specified endpoint codes.
Its relation term is a pair. For products, the first entry consists
of the three nested product codes in $V$ for \eqref{eq:marked-product}.
The first two products use the chosen codes for the endpoint types.
The third binds $r:\El_V(txy)$ and has the supplied code for the family
relation as its body.
For sums, abstract over arbitrary endpoint elements $z_0,z_1$ and
take $x,u,y,v$ to be their projections as in \eqref{eq:marked-sum}.
The body is $\widehat{\Sigma}_V(txy,\lambda r.\,\tau(x,y,r,u,v))$,
where $\tau(x,y,r,u,v)$ is the supplied code for $T(x,y,r,u,v)$.
For arbitrary $z_0,z_1$, this $V$-code decodes judgmentally to
$R_\Sigma(z_0,z_1)$.
For paths, use the $V$-code
$\widehat{\Id}_V\bigl(t\,x'\,y',\,\mathsf{transport}_{l,m}(r),\,r'\bigr)$.
For the unit, take $t(x,y)\equiv\widehat{\mathbf1}_V$, which decodes
judgmentally to $R_{\mathbf1}(x,y)$. In each case, use the formation witness
previously specified in $\mathsf{Rel}(M)$ as the second entry. Thus decoding
recovers the endpoint types by their strict decoding rules, the relation
family by the strict rules in $V$, and the specified contraction field
by projection. All four fields agree judgmentally after substitution.
The type of the named univalence witness is a proposition at either
endpoint. Let $w',r$ be the projections of the row center at the specified
left witness. Transport $r$ along a path from $w'$ to the specified right
witness to obtain the relation term for univalence.

Finally, let $(A_i,B_i,R_i,h_i)$ be a finite list of types of $\mathsf{Rel}(M)$.
Choose a strict universe $U$ jointly coding all $A_i,B_i$, and choose
$V'$ jointly coding $\El_U$ and all the $R_i$ in their combined contexts.
Apply the construction to endpoint universes $U,U$ with coding universe
$V'$. For each $i$, the two exact endpoint codes and the witness
$(\lambda x\,y.t_i(x,y),h_i)$, where $t_i$ codes $R_i$, decode to all
four original fields. Thus $\mathsf{Rel}(M)$ has enough univalent universes
and therefore belongs to $\C$. Both endpoint projections lift
types and terms strictly, so they belong to $W$ by the strict lifting
criterion \cite{KL}.
A strict homomorphism $F:M\to N$ induces
$\mathsf{Rel}(F):\mathsf{Rel}(M)\to\mathsf{Rel}(N)$ by applying $F$
componentwise to types, terms, and substitutions.\qed
\end{proof}

\subsection{Mapping spaces by descent}
\label{sec:marked-descent}

For $M\in\C$, form the set in the surrounding set-theoretic universe
\[
 I(M)=\{\,S_p\mid p\text{ is a closed univalent classifier in }LM\,\}.
\]
For a strict homomorphism $f:M\to N$, define $I(f):I(M)\to I(N)$ by
$I(f)(S_p)=S_{(Lf)(p)}$. By Lemma~\ref{lem:marked-squares}, $(Lf)(p)$
is a closed univalent classifier. If $S_p=S_q$, the same lemma gives
$p\simeq q$, so their images under $Lf$ classify the same arrows.
For composable $f$ and $g$, the classifiers $L(g\circ f)(p)$ and
$(Lg)((Lf)(p))$ are equivalent and hence have the same pullback class.
Thus $I(g\circ f)=I(g)\circ I(f)$. The identity law follows in the same
way, so $I$ is an ordinary functor to sets.
Since $I(w)$ is a bijection for every $w\in W$, $I$
induces a functor $\bar I:h\X\to\mathbf{Set}$ on the homotopy category
of the localization. Write $\int I$ for the category of elements of $I$.
The arrow over $f$ with source
$(M,s)$ has target $(N,I(f)s)$. An arrow of $\int I$ is a weak equivalence
precisely when its underlying homomorphism belongs to $W$.
The relative functor $Q:\A\to\int I$ sends $(M,u)$ to $(M,S_{p_u})$.
We call $S_{p_u}$ the \emph{pullback class of the marking} $u$.

\begin{theorem}\label{thm:mark-localization}
The functor $Q$ induces an equivalence
\[
 \A[W^{-1}]\ \simeq\ \bigl(\textstyle\int I\bigr)[W^{-1}].
\]
For marked models $(M,u),(N,v)$, the map on mapping spaces induced by forgetting the markings
identifies its source with the union of the components of
$\Map_{\X}(M,N)$ whose classes $[f]$ satisfy
$\bar I([f])(S_{p_u})=S_{p_v}$.
\end{theorem}
\begin{proof}
For $k\geq0$, an object of $\mathcal B_k$ consists of a model $M$
equipped with markings $u_0,\ldots,u_k$ having the same pullback
class and with the following edge data.
For each $i<j$, choose an exact code map $j_{ij}:U_i\to U_j$ and a
witness that it is an equivalence. Exactness gives
$\El_j(j_{ij}a)\equiv\El_i(a)$ in context $a:U_i$.
The edge data are indexed independently by pairs. Morphisms preserve
the entire list of data strictly. A morphism of $\mathcal B_k$ is a weak
equivalence precisely when its underlying homomorphism in $\C$ belongs
to $W$. The $i$th face map deletes the marking $u_i$ and its incident
edge data. These face maps make $\mathcal B_\bullet$ a semisimplicial
object in relative categories. The augmentation to $\int I$ records the
underlying model and the common class of its markings.
Constant lists with identity edges and their canonical witnesses define
a compatible family $d_k:\A\to\mathcal B_k$.
Let $p_k:\mathcal B_k\to\A$ select the last marking, so that
$p_kd_k=\id$.

We construct a natural span of objectwise weak equivalences from
$d_kp_k$ to $\id_{\mathcal B_k}$. Its middle functor $K_k$ uses
$\mathsf{Rel}(M)$, putting the marking with endpoints $(u_k,u_i)$ at
vertex $i$. In Lemma~\ref{lem:marked-relation}, use $u_k$ as coding universe.
In context $a:U_k$, the exact $u_k$-code for $\El_k(a)$ is $a$.
In context $b:U_i$, the exact $u_k$-code for $\El_i(b)$ is $j_{ik}(b)$,
where we equip $j_{kk}=\id_{U_k}$ with its canonical equivalence witness.
By \eqref{eq:marked-graph} and univalence in $u_k$, the relation between
$a:U_k$ and $b:U_i$ is equivalent to $\Id_{U_k}(a,j_{ik}b)$.
Path inversion identifies the total row at $a$ with $\fib_{j_{ik}}(a)$,
which the witness for $j_{ik}$ contracts. The total column at $b$ contracts
by path induction. These choices are functorial in the edge data. The common left
projection $q:\mathsf{Rel}(M)\to M$ belongs to $W$ by
Lemma~\ref{lem:marked-relation}. The bijection $I(q)$ sends the class
of each lifted decoder to $S_{p_{u_k}}$, so all the lifted markings
have the same pullback class.

For $i<j$, the corresponding edge in the new list of markings has endpoints
$\id_{U_k}$ and $j_{ij}$. For $a:U_k$ and $b:U_i$, its source relation is
$\RelEquiv_{U_k}(\El_k(a),\El_i(b))$. Substituting $j_{ij}b$ into the
target relation gives the same type judgmentally, since
$\El_j(j_{ij}b)\equiv\El_i(b)$. Thus the relation component is $w\mapsto w$.
The two decodings likewise give the
same relation $\El_k((\mathsf{pr}_1w)xy)$ and the identical contraction
field $\mathsf{pr}_2w$. For the proof that the edge is an equivalence, take as endpoints the
canonical identity witness and the specified witness for $j_{ij}$.
The row contraction gives a right witness related to the chosen left witness.
Since the type of proofs that $j_{ij}$ is an equivalence is a proposition,
we can transport the relation witness to the specified right witness,
as for the univalence witness in Lemma~\ref{lem:marked-relation}.

Each term defining the new list uses only the specified data of the original
list, so the two projections give natural transformations
\[
                    d_kp_k\ \longleftarrow\ K_k\
                           \longrightarrow\ \id_{\mathcal B_k}.
\]
Their components belong to $W$ by the lifting argument of
Lemma~\ref{lem:marked-relation}. Naturality and two-out-of-three give
preservation of $W$ by $K_k$. Consequently, $d_k$ induces an equivalence
upon localization for each $k$.

For a model and class $(M,s)$, the semisimplicial set of lists over
$(M,s)$ has contractible realization. It has a vertex by
Proposition~\ref{prop:marked-realization}. Given a finite subcomplex,
apply that proposition to the generic decoders of all its vertices.
The new universe has class $s$ and admits an exact code map from every
one of these code types. After localization, each exact code map $j$
induces a cartesian square between univalent classifiers with the same
pullback class. By Lemma~\ref{lem:marked-squares}, this square is an
equivalence in the arrow category. Its map on bases, the localization
of $j$, is therefore an equivalence.
The family $b\mapsto\mathsf{isContr}(\fib_j(b))$ over the target of $j$
therefore has a homotopy section. The section principle gives a term
witnessing that $j$ is an equivalence. Choose one such edge per vertex.
Appending the new universe
with these edges to each list gives a cone on the finite subcomplex,
with compatible faces. This applies also when the new vertex repeats
a vertex of the list. The realization is a CW complex, so every map from
a sphere into it factors through a finite subcomplex. The cone construction
makes each such map nullhomotopic in the realization. This nonempty CW
complex is therefore weakly contractible, hence contractible by Whitehead's
theorem~\cite{Hatcher}.

To perform descent, consider an $(n,m)$-grid in $\int I$, namely a
functor $[n]\times[m]\to\int I$ with weak equivalences in the $[m]$-direction.
Its lifts to $\mathcal B_k$ are in bijection with the lists at its
initial vertex. For each vertex $(i,j)$, apply the homomorphism assigned to
the unique arrow $(0,0)\to(i,j)$ to every marking and edge term in the
initial list. Since morphisms preserve these data strictly, this gives
the unique lift with that initial list. For fixed $(n,m)$, the augmentation
induces an equivalence from
the realization in $k$ of the grids in $\mathcal B_k$ to the discrete
space of grids in $\int I$. The realizations in $k$ and $m$ commute because
both are colimits. Realizing in $m$ gives a levelwise equivalence from
the colimit over $k$ of the relative classification diagrams of
$\mathcal B_k$ to the relative classification diagram of $\int I$.
Complete Segal space localization preserves colimits and takes each
relative classification diagram to a presentation of the corresponding
$\infty$-categorical localization \cite{MG}. Writing $\Delta_{\rm inj}$
for the category of nonempty finite ordinals $[k]$ and order-preserving
injections, we obtain
\[
 \mathop{\rm colim}_{[k]\in\Delta_{\rm inj}^{\rm op}}\mathcal B_k[W^{-1}]
               \ \simeq\ \bigl(\textstyle\int I\bigr)[W^{-1}].
\]
After localization, the $d_k$ give a map from the constant diagram on
$\A[W^{-1}]$ to the semisimplicial diagram $[k]\mapsto\mathcal B_k[W^{-1}]$.
Each component is an equivalence. The category $\Delta_{\rm inj}$ has
contractible nerve because the endofunctor adjoining a last vertex receives
natural maps from the identity and the constant one-vertex functor. This identifies the
left side with $\A[W^{-1}]$, with comparison induced by $Q$.

Finally, consider the Dwyer--Kan hammock model for the localized mapping
space of $\C$ \cite{DK}. Given $s\in I(M)$ and $t\in I(N)$, an arrow
$f:M\to N$ lifts to an arrow $(M,s)\to(N,t)$ in $\int I$ precisely
when $I(f)(s)=t$. When it exists, the lift is unique. Starting with the
source label $s$, apply $I(f)$ when following a forward arrow $f$.
When traversing a weak equivalence $w$ in reverse, apply $I(w)^{-1}$. By
functoriality of $I$, the two paths around each commutative square
give the same label at their common target. Thus a hammock lifts
uniquely to $\int I$ precisely when its terminal label is the specified
target class. For a hammock representing $[f]$ with source label $s$,
the terminal label is $\bar I([f])(s)$. This condition
respects all face maps, degeneracies and reductions of hammocks.
An arrow of $\int I$ is an identity exactly when its underlying arrow
in $\C$ is an identity. Thus a column consists entirely of identities
exactly when its lift does, and a reduced hammock lifts to a reduced
hammock. Thus the forgetful map identifies the hammock complex from
$(M,s)$ to $(N,t)$ with the union of the components of the hammock
complex from $M$ to $N$ indexed by classes $[f]$ satisfying
$\bar I([f])(s)=t$.\qed
\end{proof}

\begin{corollary}\label{cor:marked-correspondence}
Localization of marked models gives an equivalence
$L_{\mathrm{univ}}\colon\A[W^{-1}]\simeq\T_{\mathrm{univ}}$ sending
$(M,u)$ to $(LM,p_u)$. For every pair of marked models $(M,u)$ and
$(N,v)$, it induces a natural equivalence
\begin{equation}\label{eq:marked-main}
 \Map_{\A[W^{-1}]}\bigl((M,u),(N,v)\bigr)\ \simeq\
 \big\{F\in\Fun_{\lcc}(LM,LN)\core \ \big|\ S_{F p_u}=S_{p_v}\big\}.
\end{equation}
By Lemma~\ref{lem:marked-squares}, the right-hand side is the union of
components on which $F p_u\simeq p_v$ in $\Fun([1],LN)$.
\end{corollary}
\begin{proof}
By Theorems~\ref{thm:main} and~\ref{thm:mark-localization}, the unmarked
equivalence restricts to an equivalence from the mapping space between
$(M,u)$ and $(N,v)$ in $\A[W^{-1}]$ to the indicated union of components.
Over $F$, the space of comparisons is
$\Map_{\Fun([1],LN)\core}(F p_u,p_v)$. Lemma~\ref{lem:marked-squares}
identifies this fiber with a contractible space precisely on those
components. All identifications are induced by the forgetful functors
and context localization, which gives naturality in both variables.
For essential surjectivity, let $(\E,p)\in\T_{\mathrm{univ}}$. By
Theorem~\ref{thm:semantic-diagrams}, choose $M$ and an equivalence
$e:LM\simeq\E$. Applying Proposition~\ref{prop:marked-realization} to
$e^{-1}(p)$ gives a marking $u$ of $M$ with $e(p_u)\simeq p$.\qed
\end{proof}

\section{Conclusion}
\label{sec:conclusion}

In the internal language of an ordinary topos, a predicate in context
$\Gamma$ has a characteristic map $\Gamma\to\Omega$ to the subobject
classifier. Pulling back the truth arrow along this map recovers the
subobject on which the predicate holds. A univalent classifier
$p:\widetilde U\to U$ plays a similar role for dependent types.
A code $a:\Gamma\to U$ determines the family
$a^*p$, and univalence identifies loops at $a$ with self-equivalences
of that family over $\Gamma$. For example, if a univalent universe of
spaces contains a code for a two-element set, transposing its elements gives a
nontrivial loop at that code. For an elementary $\infty$-topos in the
sense of Definition~\ref{def:target}, any finite list of families is classified
by a single closed univalent classifier, even when the bases of the families differ
(Proposition~\ref{prop:joint}).

By Theorem~\ref{thm:main}, each such $\E$ admits a strict model $M$
with $LM\simeq\E$. For any $M,N\in\C$, the theorem identifies the derived
mapping space $\Map_{\X}(M,N)$ with the space of functors $LM\to LN$
preserving finite limits and dependent products. Paths between these
functors are natural equivalences. A coherent group action on $\E$ thus induces one on its
internal language after localization. For a specified closed univalent classifier $p$,
the action on $\E$ lifts to an action on $(\E,p)$ precisely when each
group element $g$ preserves $S_p$. The space of comparisons $g(p)\simeq p$
is then contractible for each $g$, so the composition homotopies lift as well
(Lemma~\ref{lem:marked-squares} and Corollary~\ref{cor:marked-correspondence}).

\appendix
\section{Related Work}

Seely interpreted a type in context as an object of a slice category and
substitution as pullback~\cite{Seely}. The coherence problem is to make
successive substitutions agree strictly with substitution along the
composite. Hofmann showed how to make the interpretation respect this
equality~\cite{HofmannInterpretation}. Maietti traced how the internal
language changes as one passes from categories with finite limits to
pretoposes and toposes~\cite{Maietti}. Clairambault and Dybjer proved the
biequivalence between locally cartesian closed categories and models of
extensional Martin-L\"of type theory~\cite{ClairambaultDybjer}.

A universe $U$ lets the language quantify over codes for $U$-small
types. A term $\Gamma\vdash a:U$ decodes to the family
$\Gamma\vdash\El_U(a)$. Hofmann and Streicher lifted a Grothendieck universe to
presheaf categories, and Streicher studied the construction for
sheaves~\cite{HofmannStreicher,StreicherUniverses}. In 2009, Awodey proposed
intensional type theory as a logic for higher toposes~\cite{AwodeyProposal}.
Shulman's 2012 lecture formulated the internal-language question for higher
categories~\cite{ShulmanInternal}. In Voevodsky's simplicial model, paths
between universe codes correspond to equivalences between the types they
decode to~\cite{KLS}.
The \emph{Homotopy Type Theory} book used this principle to transport
constructions along equivalences of types~\cite{HoTTBook}.

Voevodsky constructed a category of contexts by successively extending a
context by a type from a chosen universe. He showed how structure on the
universe gives identity types in the resulting
model~\cite{VoevodskyCSystem,VoevodskyIdentity}.
Awodey's natural models describe terms and types by a representable map of
presheaves~\cite{AwodeyNatural}. Ahrens, Lumsdaine and Voevodsky compared
this description with other accounts of context extension~\cite{AhrensLV}.
Lumsdaine and Warren used local universes to make type formation commute
strictly with substitution~\cite{LumsdaineWarren}. Bocquet obtained strict
stability using generic contexts~\cite{BocquetGeneric}.

Comparisons between models draw on Brown's categories of fibrant
objects~\cite{Brown} and on Dwyer and Kan's simplicial localization, which
assigns a derived mapping space to each pair of objects~\cite{DK}.
Cisinski showed that an exact
functor between categories of fibrant objects induces an equivalence after
localization if it induces one on homotopy categories~\cite{Cisinski}.
Joyal's tribes brought this approach to dependent types~\cite{Joyal}.
Isaev constructed model structures on categories of models of type
theory~\cite{Isaev}, and Kapulkin and Lumsdaine developed the homotopy
theory of contextual categories~\cite{KL}. More recently, Otten and Spadetto proved a
biequivalence between structured path categories and models in which
the computation rule for identity elimination holds propositionally~\cite{OttenSpadetto}.

In Lurie's account of Grothendieck $\infty$-toposes, object classifiers
serve as universes for relatively small families~\cite{LurieHTT}.
Shulman constructed models with strict univalent universes for every such
topos, and Riehl traced this interpretation from spaces to the general
case~\cite{Riehl,Shulman}. Stenzel related small fibrations in simplicial
presheaf presentations to relatively compact maps in the underlying
$\infty$-categories~\cite{StenzelCompactness}. Lo Monaco gave a size
criterion for every such topos to have enough universes closed under
dependent~products~\cite{LoMonaco}. Stenzel and
Rasekh also showed how to recognize a univalent family by applying Rezk's
completeness condition to its associated Segal
object~\cite{RasekhUnivalence,Rezk,StenzelCompleteness}.
Geometric HoTT gives an internal language for Grothendieck $\infty$-toposes,
with interpretations of theories corresponding contravariantly to geometric
morphisms between their classifying $\infty$-toposes~\cite{MaruyamaDuality}.

Anel's study of $\pi$-finite spaces shows how closure under dependent sums
restricts the families a univalent universe can classify. Every map in
this category admits a univalent classifier.
A univalent classifier in $\pi$-finite spaces that is closed under dependent
sums can classify only monomorphisms. The subobject classifier $1\to 2$
classifies all monomorphisms, and these are closed under composition.
Anel also characterized closure under
identity types by the relative diagonal of the classifier~\cite{Anel}.
Rasekh constructed elementary higher toposes by filter quotients and later
applied this construction to models of homotopy type
theory~\cite{RasekhFilter,RasekhNonstandard}. The higher tripos-to-topos
construction yields a hierarchy of closed univalent universes from
indexed logical data~\cite{MaruyamaTripos}. Apol and Petrowitsch require
each arrow to belong to the pullback class $S_p$ of a univalent family
$p$, with $S_p$ closed under composition and dependent products~\cite{AP}.
In this paper, we also require $\Delta_p\in S_p$, so the identity types
of a decoded family have codes in the same universe.

Diagrams make it possible to follow an interpretation as the model varies.
Shulman constructed univalent universes for inverse diagrams and extended
the construction to allow automorphisms in the indexing
category~\cite{ShulmanInverse,ShulmanEI}. Kapulkin and Lumsdaine developed
inverse diagrams in categories with attributes~\cite{KapulkinLumsdaineDiagrams}.
Uemura used fibred fibration categories to interpret logical
relations~\cite{UemuraFibred}. In his later work on diagrams of
$\infty$-logoses, modalities express how to pass from the internal
language at one vertex to that at another~\cite{Uemura}.
Kapulkin and Li used Artin--Wraith gluing to construct pointed univalent
universes, in which a chosen inverse of the identity-to-equivalence map
sends the identity equivalence to reflexivity. They proved that pointed
univalence passes to diagrams indexed by a finite inverse category when
the base model satisfies pointed functional extensionality~\cite{KapulkinLi}.

A universe can itself be part of the structure a translation preserves.
Van der Weide's extended treatment of univalent $1$-categories includes
elementary toposes with a natural numbers object and a specified Tarski
universe~\cite{VanDerWeide}. For the elementary $\infty$-toposes considered
here, a functor $F$ preserving finite limits and dependent products preserves
the specified classifier up to equivalence precisely when $S_{F(p)}=S_q$,
where $p$ and $q$ are the source and target classifiers. The space of
equivalences $F(p)\simeq q$ is then contractible.
\end{document}